\documentclass{aa}
\usepackage{graphicx}
\graphicspath{{figures/}}%
\usepackage{amssymb}
\usepackage{array}
\usepackage[colorlinks=true,linkcolor=blue,citecolor=blue,urlcolor=blue]{hyperref}
\newcommand{\NEtwo}{NE2025}
\newcommand{\NEone}{NE2001}
\newcommand{\Ra}{R_{\rm a}}

\begin{document}

\title{NE2025 over-predicts angular broadening near the Galactic plane: A test of Galactic electron density models with VLBI core sizes of active galactic nuclei
\thanks{The per-source table is only available in electronic form at the CDS via anonymous ftp once published 
}
}
\titlerunning{Testing NE2025 with VLBI core sizes of AGN}
\author{Alejandro Mus\inst{1,2,3}}
\authorrunning{Mus, A.}
\institute{Soft Computing, Image Processing and Aggregation Research Group (SCOPIA) \& Modelling and Imaging Radio Astronomical Data (MIRADA), Department of Mathematics and Computer Science, University of the Balearic Islands, Spain\\ \email{alejandro.mus@uib.cat}
\and Artificial Intelligence Research Institute of the Balearic Islands (IAIB), Spain
\and Health Research Institute of the Balearic Islands (IdISBa), Spain}
\date{Received ...; accepted ...}

\abstract
{The Galactic electron-density model \NEtwo{} was calibrated on pulsar distances, dispersion and pulse broadening. Its angular-broadening predictions for extragalactic sources are untested.}
{We test the plane-wave scattering predictions of \NEtwo{}, \NEone{} and YMW16 against very long baseline interferometry (VLBI) core sizes of active galactic nuclei (AGN).}
{We use the 2.3-GHz core sizes of 1672 AGN measured by \citet{koryukova2022} on Astrogeo data, a prior-free bound (Galactic broadening cannot exceed the observed size) and a forward model that simulates the observed sizes from high-latitude intrinsic sizes and a log-normal scattering measure (SM) distribution.}
{\NEtwo{} predicts more broadening than the observed size, by more than $2\sigma$, for 75\% of the sources at $|b|<2^\circ$ and 69\% at $2^\circ$--$5^\circ$. YMW16 does so for 91\% and 87\%, \NEone{} for only 31\% and 29\%, and at $|b|>10^\circ$ \NEtwo{} fails for at most 11\%. The result holds for the independent sizes of \citet{Pushkarev15}, for our beam-aware fits of 99 random sources (65\% over-predicted) and for the visibility amplitudes alone. The median SM of these sightlines is below 0.51 times the \NEtwo{} value (one-sided 95\%), and the forward model favours about one tenth of it; \NEtwo{} can describe the mean SM only if the SM varies by 1.0--1.3\,dex between sightlines, more than its calibration pulsars indicate. Most of the excess comes from the Perseus arm, whose SM rose about tenfold from \NEone{}, and from clumps towards Cygnus and Gum/Vela. Lowering the Perseus-arm fluctuation parameter three- to fivefold removes a third to a half of the outer-Galaxy violations, with almost no change in pulsar residuals.}
{Near the Galactic plane, \NEtwo{} over-predicts the median SM towards compact AGN by at least a factor of two, and probably about ten. \NEone{}, calibrated partly on extragalactic sizes, over-predicts much less. AGN core sizes are a constraint that \NEtwo{} does not yet use.}

\keywords{Scattering -- ISM: structure -- Galaxy: structure -- Galaxies: active -- Techniques: high angular resolution}

\maketitle

\section{Introduction}\label{sec:intro}

Models of the Galactic free-electron density turn a sightline into predictions of the dispersion measure (DM) and of the scattering of compact radio sources. Scattering is described by the scattering measure (SM), the path integral of the strength of the electron-density fluctuations, and it determines three observables: the angular broadening of a source, the temporal broadening $\tau$ of pulsar pulses, and the scintillation bandwidth \citep{NE2001}. For a Kolmogorov spectrum of the fluctuations, the angular broadening scales with frequency as $\nu^{-11/5}$ \citep{rickett1990,armstrong1995}.

\NEone{} \citep{NE2001} has been the standard model for scattering. It describes the electron-density fluctuations through a fluctuation parameter $F$ for each component, so that $\mathrm{SM}\propto\int F n_e^2\,\mathrm{d}s$, with $n_e$ the electron density and $s$ the path length along the sightline. Its successor, \NEtwo{} \citep{ocker2026}, keeps this framework but refits the thick and thin discs, the spiral arms, the Gum/Vela and Cygnus regions and the Galactic Centre, using 171 pulsar distances, 4154 pulsar DMs and 568 pulsar scattering measurements. %
Its scattering predictions improved for pulsars, but those for extragalactic sources remain to be tested \citep[][Sect.~10.2]{ocker2026}.

Extragalactic sources are the natural test. A source far behind the Galaxy illuminates the scattering medium with a plane wave, and its angular broadening weights the medium uniformly along the whole sightline. For Galactic sources the weighting is not uniform: angular broadening favours material close to the observer, and pulse broadening favours material midway between the pulsar and the observer \citep{NE2001}. Extragalactic broadening has been used before, for example to constrain the outer Galactic disc \citep{lazio1998a,lazio1998b}, and \NEone{} used it in its calibration. Very long baseline interferometry (VLBI) surveys have since measured the core sizes of thousands of active galactic nuclei (AGN) at 1.4--86\,GHz, and the cores are larger near the Galactic plane \citep{Pushkarev15,koryukova2022}. \citet{koryukova2022} compared their scattering sizes with \NEone{}. Through the Galactic plane their scattering sizes agree with \NEone{} on average, but for 677 of their 1411 sources they find no dominant scattering, although \NEone{} predicts 0.1--8\,mas at 1\,GHz. %
To our knowledge, \NEtwo{} has not been tested against a sample of extragalactic sources.

The difficulty in such tests is the intrinsic size of the source. The observed core is the intrinsic core convolved with the scattering kernel, so for Gaussian shapes the two sizes add in quadrature. The scattering part scales as $\nu^{-k_{\rm s}}$, with $k_{\rm s}=2.2$ for a Kolmogorov spectrum and 2 for a Gaussian screen \citep[see the summary in][Sect.~1]{koryukova2022}, and the intrinsic part as $\nu^{-k_{\rm i}}$. A core size measured at two frequencies can be split into the two parts only if $k_{\rm i}$ is known. For the self-absorbed core of a conical jet $k_{\rm i}=1$ \citep{blandford1979}, and \citet{koryukova2022} fixed $k_{\rm i}$ at this value. Measured indices, however, scatter widely around it (Sect.~\ref{sec:method}), and we show for J1925+2106 that the choice of $k_{\rm i}$ alone turns an upper limit into an apparently significant detection (Sect.~\ref{sec:kory} and Appendix~\ref{sec:j1925}).

We therefore base the test on a bound that needs no assumption about $k_{\rm i}$: the Galactic broadening at the lowest frequency cannot be larger than the whole observed size. We apply it to \NEtwo{}, to \NEone{} and to YMW16, the model of \citet{ymw16}, three models that differ in how their scattering was calibrated. We repeat it with a second, independently fitted set of core sizes, with beam-aware fits of our own and with a bound taken directly from the visibilities. Section~\ref{sec:data} describes the data and models, Sect.~\ref{sec:method} the estimators and the forward model, Sect.~\ref{sec:results} the results, and Sect.~\ref{sec:discussion} what the results imply for \NEtwo{}; Appendix~\ref{sec:j1925} presents the case of J1925+2106.

\section{Data and models}\label{sec:data}

\subsection{VLBI core sizes}\label{sec:sizes}
Our main sample is the core-size catalogue of \citet{koryukova2022}. It is built from the Astrogeo database of calibrated VLBI data\footnote{\url{http://astrogeo.org/vlbi_images/}}, maintained by L.~Petrov, which collects geodetic VLBI observations, the Very Long Baseline Array (VLBA) Calibrator Surveys, the MOJAVE programme (Monitoring Of Jets in Active galactic nuclei with VLBA Experiments) and other VLBI surveys at 1.4--86\,GHz \citep[][Sect.~2]{koryukova2022}. For every observation, \citet{koryukova2022} fitted two circular Gaussian components, a core and a jet, directly to the visibilities with nested sampling \citep{plavin2022}, without imaging. Their public table~2\footnote{\url{https://cdsarc.cds.unistra.fr/viz-bin/cat/J/MNRAS/515/1736}} lists the full width at half maximum (FWHM) of the core and its uncertainty per source, frequency and epoch for all these fits: 105\,357 measurements of 17\,474 sources. In their own analysis, \citet{koryukova2022} then discarded measurements whose core-size uncertainty exceeds 50\% of the size, which also removes most unresolved cores. We use the full table and do not apply this cut, for two reasons. First, the cut serves their aim, which is to separate the scattering and intrinsic sizes with two frequencies and therefore needs precise sizes, whereas the bound we test (Sect.~\ref{sec:method}) needs only an upper limit on the scattered size, and an imprecise or unresolved core still provides one: it enters with its uncertainty, or as an upper limit. Second, the cut selects on the measured size. Because the relative uncertainty grows as the size shrinks, it removes the smallest measurements preferentially, raises the median sizes and discards the most compact cores altogether, which are the cores that constrain an over-predicted broadening most strongly. For the sources tested here it would remove 37\% of the S-band measurements. Nevertheless, we also give the results with the cut in Sect.~\ref{sec:robust}: \NEtwo{} is still decisively over-predicted for most sources near the plane. %

We group the measurements by band (S 2.0--2.6, C 4.0--5.2, X 7.0--9.0, U 12--16 and K 20--26\,GHz) and do not use the other frequencies. The main test uses the S-band sizes (median 2.31\,GHz), where the scattering is largest. The other bands serve as checks: the X-band sizes (median 8.67\,GHz; C-band for five sources) to repeat the test and to separate the scattering from the intrinsic size, and the U- and K-band sizes (15.4 and 24.4\,GHz) to compare the intrinsic sizes of cores near the plane and at high latitude (Sects.~\ref{sec:method} and \ref{sec:results}). For each source and band, the size is the median over the $n$ epochs. Its uncertainty, $\sigma_\theta$, is the larger of the standard error of the median, $\sqrt{\pi/2}\times1.4826\,\mathrm{MAD}/\sqrt{n}$ with MAD the median absolute deviation of the epoch sizes, and the median formal error divided by $\sqrt{n}$ (the formal error for $n=1$). The nested-sampling errors do not include calibration and self-calibration effects and are therefore underestimated \citep{koryukova2022}, so we add a 10\% systematic floor in quadrature. We refer to these per-source sizes as the catalogue sizes. %

A Gaussian smaller than a limit set by the beam and by the signal-to-noise ratio $R$ of the component cannot be distinguished from a point source \citep{kovalev2005,lobanov2005}. For natural weighting, the limit is
\begin{equation}
\theta_{\rm lim}=2^{3/2}\,b\,\left[\frac{\ln2}{\pi}\,\ln\frac{R}{R-1}\right]^{1/2},
\label{eq:lobanov}
\end{equation}
where $b$ is the beam FWHM along the direction of interest \citep[][Eq.~2]{lobanov2005}. The catalogue gives neither beams nor $R$, so we use a fixed proxy, $\theta_{\rm min}=0.05\,\lambda/B_{\rm max}$, with $\lambda$ the observing wavelength and $B_{\rm max}=8611$\,km the longest VLBA baseline. At 2.27\,GHz this is 0.158\,mas, which equals $\theta_{\rm lim}$ for $b=0.7\,\lambda/B_{\rm max}$ and $R=346$. %
We call a size resolved if its median over epochs exceeds both three times the formal error and $\theta_{\rm min}$. Otherwise we use an upper limit (UL), the size plus twice its uncertainty. %
The proxy is not conservative for every source. In the beam-aware fits of this work (Appendix~\ref{app:ownfits}), the S-band limit $\theta_{\rm lim}$ is a median 2.1 times $\theta_{\rm min}$ (16--84\% range 1.2--4.9). The choice of limit does not change test (a), however: a UL is the size plus twice its uncertainty, which is the same bound that test (a) uses for a resolved size (Sect.~\ref{sec:method}), so the limit only decides how a source is labelled. Whether a small catalogue size really excludes the predicted broadening is tested with the beam-aware fits and a calibrated likelihood-ratio test (Sect.~\ref{sec:robust}). %

There are 4816 sources with an S-band size and a size in at least one other band; 49, 74 and 188 of them lie at $|b|<1^\circ$, $1^\circ$--$2^\circ$ and $2^\circ$--$5^\circ$. %
In practice every tested source has an S-band size, which we use as the low band ($\nu_{\rm lo}\approx2.3$\,GHz). %

As a second, independently fitted set of sizes we use the median core sizes of \citet[][hereafter PK15]{Pushkarev15}\footnote{\url{https://cdsarc.cds.unistra.fr/viz-bin/cat/J/MNRAS/452/4274}}. They come from an older, overlapping set of the same survey data (the Radio Fundamental Catalog observations of 1980--2014), modelled with two circular Gaussians using the modelfit task of Difmap \citep{difmap}. PK15 excluded epochs in which the core is smaller than the resolution limit of \citet{kovalev2005} or has $R<10$, and they give no errors or upper limits. We match the two catalogues by name and position (within $0.1^\circ$), which leaves 1270 sources; three PK15 names at $-1^\circ<\delta<0^\circ$ carry the wrong declination sign and are excluded. %

We evaluate the models towards all 653 sources at $|b|<10^\circ$, all 719 at $10^\circ<|b|<20^\circ$ and a fixed random subset of 300 at $|b|>20^\circ$, 1672 sources in total. The catalogue lists three of them under two Astrogeo names each (J0735+2341, J1812$-$0648 and J2020+2942); we merge their epochs and drop the sessions listed under both names, which are the same observation fitted twice. %

For J1925+2106 (Appendix~\ref{sec:j1925}) and for a random subsample of 100 plane sources (Appendix~\ref{app:ownfits}), we fitted the cores ourselves. We used the calibrated visibilities from Astrogeo and, for J1925+2106 at 15\,GHz, from the MOJAVE programme \citep{lister2018}. These fits use elliptical cores and the limit of Eq.~(\ref{eq:lobanov}) computed from each data set (Appendix~\ref{app:fits}).

\subsection{Galactic models}\label{sec:models}
We evaluate \NEone{} and \NEtwo{} with \texttt{mwprop} v2.0.5 \citep{ocker2024_ne2001p,ocker2026}, integrating to 20\,kpc. For the 311 sightlines at $|b|<5^\circ$, integrating to 50\,kpc changes the predicted broadening by a median fraction of $3\times10^{-5}$ and by at most 4\%, and it changes no verdict of the test below. %
For each sightline the code returns SM and the plane-wave broadening $\theta_{\rm X}=128\,\mathrm{SM}^{0.6}$\,mas at 1\,GHz (SM in kpc\,m$^{-20/3}$), which we scale as $\theta_{\rm pred}(\nu)=\theta_{\rm X}\,\nu_{\rm GHz}^{-2.2}$. The core sizes of both catalogues are FWHM diameters, and \citet{ocker2026} compare the model angular diameter directly with measured angular sizes (their table~2), so we compare $\theta_{\rm pred}$ with the catalogued sizes without conversion.

We checked the implementation against \citet{ocker2026}. For the four Galactic Centre neutron stars of their table~2, \texttt{mwprop} reproduces the published pulse broadening $\tau$ and angular broadening $\theta_{\rm d}$ of both models to within 0.049\,dex. For 200 random sightlines, the ratio of the maximum DM of \NEtwo{} to that of \NEone{} has mean $0.946$ and rms $0.095$, compared with the published $0.93$ and $0.11$. The returned $\theta_{\rm X}$ equals $128\,\mathrm{SM}^{0.6}$ exactly, with SM the unweighted line integral. %
Along the 653 sightlines at $|b|<10^\circ$, \NEtwo{} predicts a median SM 4.9 times that of \NEone{}, rising to about 9 times at $|b|<2^\circ$ and $100^\circ<l<260^\circ$, while the DM changes by only $-0.05$\,dex. %
This follows from the refit spiral arms: the peak densities of arms 2, 3 (Carina--Sagittarius) and 4 (Perseus) rose from $(1.2,1.3,1.0)$ to $(1.5,2.7,3.7)\times0.030$\,cm$^{-3}$, while the arm fluctuation parameter fell only from 5 to 3.7 \citep[][table~1]{ocker2026}. %

For comparison we also use YMW16 \citep{ymw16}, evaluated with \texttt{pygedm} \citep{pygedm}. YMW16 is fitted to pulsar DMs only and has no fluctuation parameter: its scattering output is the empirical pulsar $\tau$--DM relation of \citet{krishnakumar15}, whose rms scatter is about an order of magnitude. We take $\tau$ for a pulsar at a distance $D=20$\,kpc and convert it with the uniform-medium relations of \NEone{}, $\tau=1.10\,\mathrm{ms}\,\mathrm{SM}^{6/5}\nu^{-22/5}D$ and $\theta_{\rm X}=128\,\mathrm{SM}^{3/5}$\,mas, into $\theta_{\rm X}=128\,(\tau_{\rm ms}/1.10\,D_{\rm kpc})^{1/2}$\,mas. Applied to the $\tau$ predicted by \NEone{} and \NEtwo{} themselves, this conversion reproduces their $\theta_{\rm X}$ to within 6\% in the median at $|b|<5^\circ$, with a 16--84\% range of 0.81--1.21 between sightlines for \NEtwo{}. The result depends on the adopted path length: the DM, and with it $\tau$, has saturated at 20\,kpc, so $\theta_{\rm X}$ scales as $D^{-1/2}$. With $D=50$\,kpc it is lower by a factor of 0.63. We compute YMW16 only at $|b|<10^\circ$, where the path through the Galactic electrons is long. %

\section{Method}\label{sec:method}

We compare the models with the core sizes in two ways. Test (a) is a bound that holds for any intrinsic size, and it is the basis of our conclusions. Test (b) separates the scattering from the intrinsic size with two bands, at the price of an assumption about the intrinsic frequency index $k_{\rm i}$, and we use it only as supporting evidence. A forward model then asks whether patchiness of the scattering medium or the selection of VLBI sources could make a correct model fail test (a).

\subsection{Test (a): prior-free bound}
If the intrinsic core and the scattering kernel are Gaussian, the observed size is $\theta_{\rm obs}^2=\theta_{\rm int}^2+\theta_{\rm scat}^2$. Since $\theta_{\rm int}^2\ge0$, the scattering size can never exceed the observed size, whatever the intrinsic size. A correct model must therefore give $\theta_{\rm pred}\le\theta_{\rm obs}$, apart from measurement errors and the scatter of the real SM around the model (Sect.~\ref{sec:fwd}). For each source we form
\begin{equation}
\Ra=\theta_{\rm obs}(\nu_{\rm lo})/\theta_{\rm pred}(\nu_{\rm lo}),
\end{equation}
using the UL when the size is unresolved. We call a source decisively over-predicted when $\theta_{\rm obs}+2\sigma_\theta$ (or the UL) is smaller than $\theta_{\rm pred}$. The fraction of such sources in a group, $f_{\rm over}$, is the main statistic of the test. We form groups by sky region and by Galactic latitude (Table~\ref{tab:regions}): $|b|<2^\circ$, $2^\circ$--$5^\circ$ and $5^\circ$--$10^\circ$, and two control bands, $10^\circ<|b|<20^\circ$ and $|b|>20^\circ$, where the predicted broadening is small and a correct model should rarely fail the test.

The test is one-sided. It cannot show that a model under-predicts, because a small predicted broadening is always compatible with a large observed size. Its weakness is the reverse: a large intrinsic size hides an over-prediction. The fractions $f_{\rm over}$ are therefore lower limits on the fraction of sightlines where the model is too high.

The same inequality also bounds the SM. In the models, the broadening of an extragalactic source scales as $\theta\propto\mathrm{SM}^{3/5}$ \citep{NE2001}, the relation for a Kolmogorov spectrum \citep{rickett1990}, so $\mathrm{SM}_{\rm real}/\mathrm{SM}_{\rm model}=(\theta_{\rm scat}/\theta_{\rm pred})^{5/3}\le(\theta_{\rm obs}/\theta_{\rm pred})^{5/3}$ for every source. If each value of a set is bounded, so is its median, and the median of $\Ra^{5/3}$ therefore bounds the median ratio of real to model SM. The bound needs no assumption about intrinsic sizes, about the distribution of SM between sightlines or about selection. We evaluate it with each size at its $2\sigma_\theta$ bound (or UL) and take its uncertainty from the spatial block bootstrap of Sect.~\ref{sec:fwd}. %

Test (a) assumes Gaussian shapes, whereas the predicted broadening is the FWHM of the scattered image \citep{NE2001} for a Kolmogorov spectrum, whose kernel is not a Gaussian. We injected Kolmogorov kernels with image FWHM of 1--6\,mas into the $uv$ coverage and noise of 20 S-band data sets of Appendix~\ref{app:ownfits} and fitted a single elliptical Gaussian. The fitted FWHM is a median 1.11--1.35 times the image FWHM, larger for the smaller kernels, and smaller than it in only 1\% of the cases. A source broadened by Kolmogorov turbulence therefore does not have an exactly Gaussian image, and a Gaussian fitted to it comes out larger than the predicted width. The observed size is then overestimated rather than underestimated, so a correct model passes test (a) more easily, and the test is slightly conservative. For a square-law structure function, which applies when the inner scale of the turbulence exceeds the diffraction scale, the kernel is Gaussian and the fit is exact; its frequency scaling, $k_{\rm s}=2$, is tested in Sect.~\ref{sec:robust}. %

The models also predict an isotropic size, whereas scattering near the plane can be anisotropic. We take the isotropic prediction to correspond to the area-equivalent diameter $\sqrt{\theta_{\rm maj}\theta_{\rm min}}$ of an anisotropic kernel, with $\theta_{\rm maj}$ and $\theta_{\rm min}$ the FWHM of its major and minor axes, which keeps the solid angle of the scattered image. The observed area-equivalent size cannot be smaller than that of the kernel, whatever its anisotropy (Sect.~\ref{sec:robust}), so it is the quantity we test. A single axis is not: the minor axis of an elongated kernel can lie below the isotropic prediction without contradicting the model (Appendix~\ref{sec:j1925}).

\subsection{Test (b): two-band separation}
With the S-band size and one higher band (X, else U, else C, at $\nu_{\rm hi}\ge1.8\,\nu_{\rm lo}$), the relation
\begin{equation}
\theta^2(\nu)=\left(a\,\nu^{-k_{\rm s}}\right)^2+\left(c\,\nu^{-k_{\rm i}}\right)^2,
\end{equation}
with $\nu$ in GHz and $k_{\rm s}=2.2$, gives two linear equations for $a^2$ and $c^2$; $a$ and $c$ are the scattering and intrinsic sizes at 1\,GHz, and $a$ can be compared directly with $\theta_{\rm X}$. The solution depends strongly on $k_{\rm i}$. Instead of fixing it, we draw it from the empirical distribution of the two-band indices of sources at $|b|>20^\circ$, where scattering is weak, with both bands resolved: 1290 sources, median 0.965, 16--84\% range 0.56--1.36. Near the plane the median index rises to 1.48 at $|b|<2^\circ$, as expected if scattering steepens the size--frequency relation there. %
We draw the sizes from their errors (or uniformly below the UL) and $k_{\rm i}$ from the reference distribution, 400 times per source. A source counts as a detection when the 16th percentile of $a$ is positive and $P(a^2>0)>0.95$.

\subsection{Forward model of patchiness and selection}\label{sec:fwd}
Test (a) compares a single model prediction with a single source, and two effects could make a correct model fail it. First, the real SM scatters around any smooth model. \NEtwo{} was tuned so that, for pulsars, $\log_{10}(\tau_{\rm mod}/\tau_{\rm obs})$ has a median of $-0.0001$ and an rms of 0.76 \citep[][Sect.~6]{ocker2026}. Since $\tau\propto\mathrm{SM}^{1.2}$ \citep{NE2001}, this corresponds to $\sigma=0.63$\,dex in SM if the residuals come only from the amplitude of the turbulence, with its distribution along the path fixed. A screen at another distance changes $\tau$ without changing the plane-wave SM, so we use 0.63\,dex as an amplitude-equivalent reference, not as a measured spread in SM. Second, VLBI catalogues contain only sources compact enough to be detected on long baselines, and this may favour weakly scattered sightlines. %

We simulate each sightline 40 times, so that the 311 sightlines at $|b|<5^\circ$ give 12\,440 simulated values. We have tested this number by repeating the simulations with 160 draws per sightline: the best fits change by at most one grid step, and the edges of the allowed regions that we quote do not change. The true SM is %
\begin{equation}
\log_{10}\mathrm{SM}=\log_{10}\mathrm{SM}_{\rm model}+\mu+\sigma z,\qquad z\sim N(0,1),
\end{equation}
where $z$ is a standard normal variable, $\mu$ is a systematic offset of the model and $\sigma$ the log-normal spread. The intrinsic size, its error and its resolution status are copied from a random member of the 3487 S-band sources at $|b|>20^\circ$, so that the simulation carries the real distribution of intrinsic sizes and the real measurement limits. Detectability is a cut $\theta<\theta_{\max}$ at S-band, with $\theta_{\max}=10$, 20 or 40\,mas, or no cut; the largest S-band core in the whole catalogue is 40.70\,mas. Each observed direction holds one detected source, so the cut is applied per direction: the simulated values of a sightline are resampled from its own draws that pass the cut. Pooling the surviving draws of all sightlines instead would give more weight to directions where detection is easy. A cut on size is only a proxy for detectability, which also depends on the correlated flux density on long baselines. The catalogue gives no flux densities, so we cannot model this. %

A simulated source is reported as a UL only if its template source is unresolved and its scattered size remains below the template UL. Added scattering can thus make a source resolved, and ULs enter the simulated and the observed $\log\Ra$ in the same way. %

We compare the simulated and observed $\log\Ra$ distributions with a two-sample Kolmogorov--Smirnov (KS) test and consider three hypotheses. Under H$_{\rm exact}$ ($\mu=0$, $\sigma=0$) the model is right on every sightline. Under H$_{\rm med}$ ($\mu=0$, $\sigma=0.63$) the model gives the median SM, with the spread found for pulsars. Under H$_{\rm mean}$ ($\sigma=0.63$, $\mu=-\tfrac{\ln10}{2}\sigma^2=-0.46$) the model gives the mean SM over many sightlines, which rare strongly scattered paths raise above the typical one, so that the median of the log-normal lies lower by $\mu$. The mean of a log-normal grows with its spread, so we also follow the line $\mu=-\tfrac{\ln10}{2}\sigma^2$, along which the model is the mean SM for any spread $\sigma$. Finally we scan $\mu$ and $\sigma$ on a grid without fixing what the model represents: the region that reproduces the observed distribution gives, for each assumed spread, the offset of the median SM that the data require (Sect.~\ref{sec:fwdres}). In a synthetic test, an input $\mu=-0.5$ is recovered as $-0.55$. %

The KS $p$-values treat the sightlines as independent, and they become extremely small for large samples even when the remaining differences are systematic. We calibrated them by simulation: data sets drawn independently per sightline from the fitted log-normal itself give smaller KS distances than the observed one, both for the best free fit and along the mean line (calibrated $p<0.01$ and 0.012). The sightlines are therefore not independent draws from a log-normal around the model, either because neighbouring sightlines share structure or because the log-normal is only approximate. We use the KS values only to rank hypotheses: below, ``allowed'' means a nominal $p>0.05$, whose coverage is not established, and the edges of such regions are not confidence limits. We take the uncertainties of $\mu$ and $\sigma$ from a bootstrap, which refits many samples drawn with replacement from the data and uses the spread of the refitted values as the uncertainty. Neighbouring sightlines cross the same screens and the same parts of the model, so drawing single sightlines would underestimate the uncertainties. We therefore draw blocks (a spatial block bootstrap): the sightlines are grouped in blocks of $10^\circ$ in Galactic longitude, the blocks are drawn with replacement 1000 times, and each resample is fitted by the smallest KS distance on the grid. %

The template intrinsic sizes come from high-latitude sources, whereas many plane sources were observed in other surveys. At 15 and 24\,GHz, where the broadening is much smaller, the cores at $|b|<5^\circ$ in the same catalogue are larger than those at $|b|>20^\circ$: the median resolved sizes are 0.190 against 0.137\,mas (26 and 565 sources), a factor of 1.39, and 0.119 against 0.097\,mas (93 and 290 sources), a factor of 1.22. The excess is not scattering: scaled as $\nu^{-2.2}$ to 2.3\,GHz it would amount to 8.5\,mas (12.3\,mas from 24\,GHz), whereas the median resolved S-band core at $|b|<5^\circ$ is 2.29\,mas. Source by source, the scattering allowed by the S-band bound, scaled to 15\,GHz as $\nu^{-2.2}$, is at most a median 24\% of the U-band size (11\% at K-band, 20 sources each), and the U-band cores corrected for this maximum scattering are still 1.29 times the high-latitude median (1.22 at K-band). The excess is therefore intrinsic or reflects a difference between the samples, which are small and, because the catalogue has no flux densities, not matched in flux. The assumption of the forward model that plane and high-latitude sources share one intrinsic size distribution therefore holds only approximately. We test this by multiplying the template sizes by $f=1.2$, 1.4 and 2.0 (Sect.~\ref{sec:fwdres}). %

\section{Results}\label{sec:results}

\begin{figure*}
\sidecaption
\includegraphics[width=0.55\textwidth]{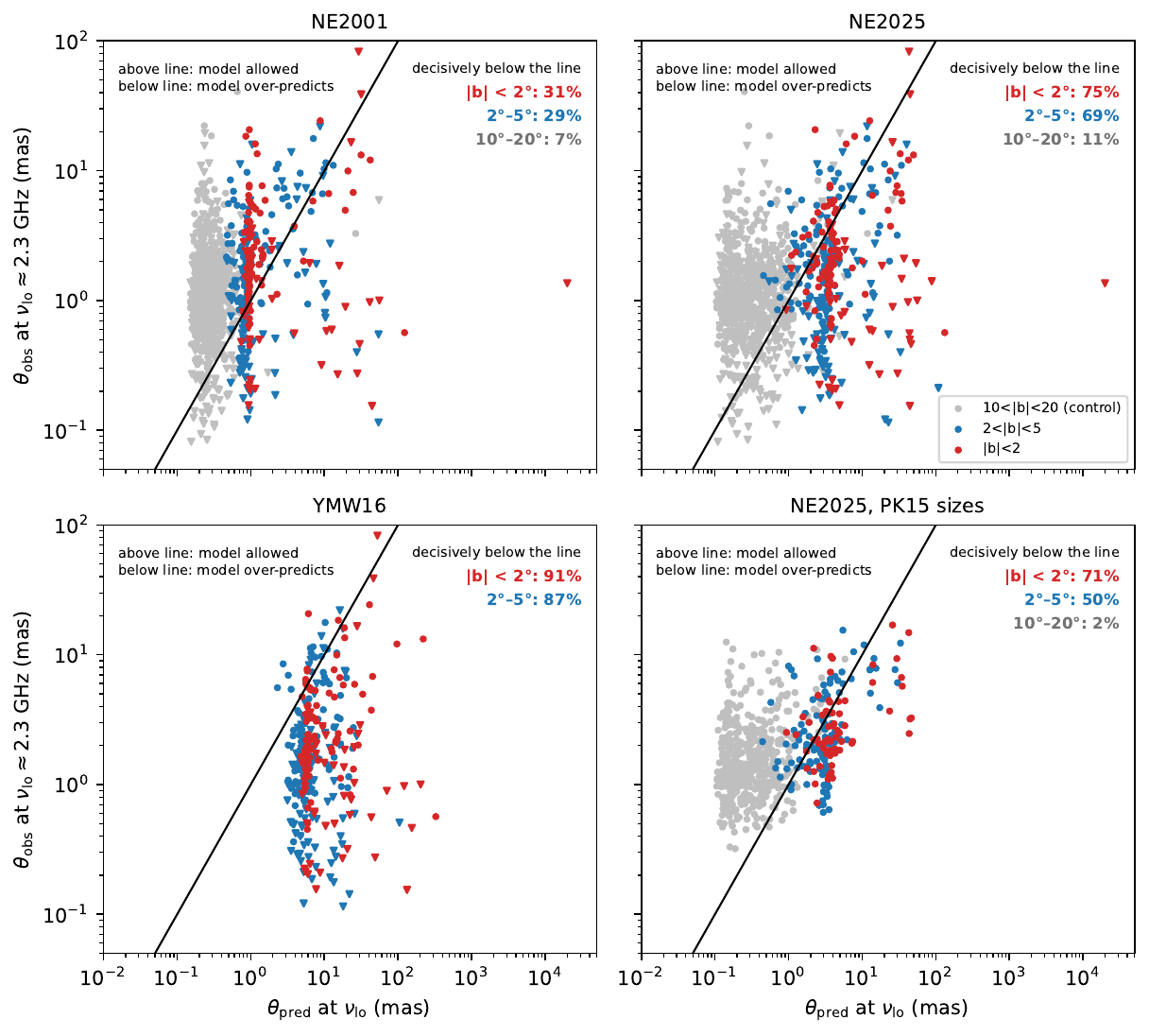}
\caption{Observed S-band core size against the predicted Galactic broadening at the same frequency, for \NEone{}, \NEtwo{} and YMW16 with the sizes used here, and for \NEtwo{} with the sizes of \citet{Pushkarev15} (bottom right; no upper limits). Red: $|b|<2^\circ$; blue: $2^\circ<|b|<5^\circ$; grey: the $10^\circ<|b|<20^\circ$ control (YMW16 is computed only at $|b|<10^\circ$). Triangles are upper limits. Below the line the model predicts more broadening than the whole observed size; the numbers in the upper right of each panel give the percentage of sources in each latitude group that lie decisively below it (Sect.~\ref{sec:method}; for the PK15 sizes, with a 10\% error).}
\label{fig:obspred}
\end{figure*}

\begin{figure*}
\centering
\includegraphics[width=0.85\textwidth]{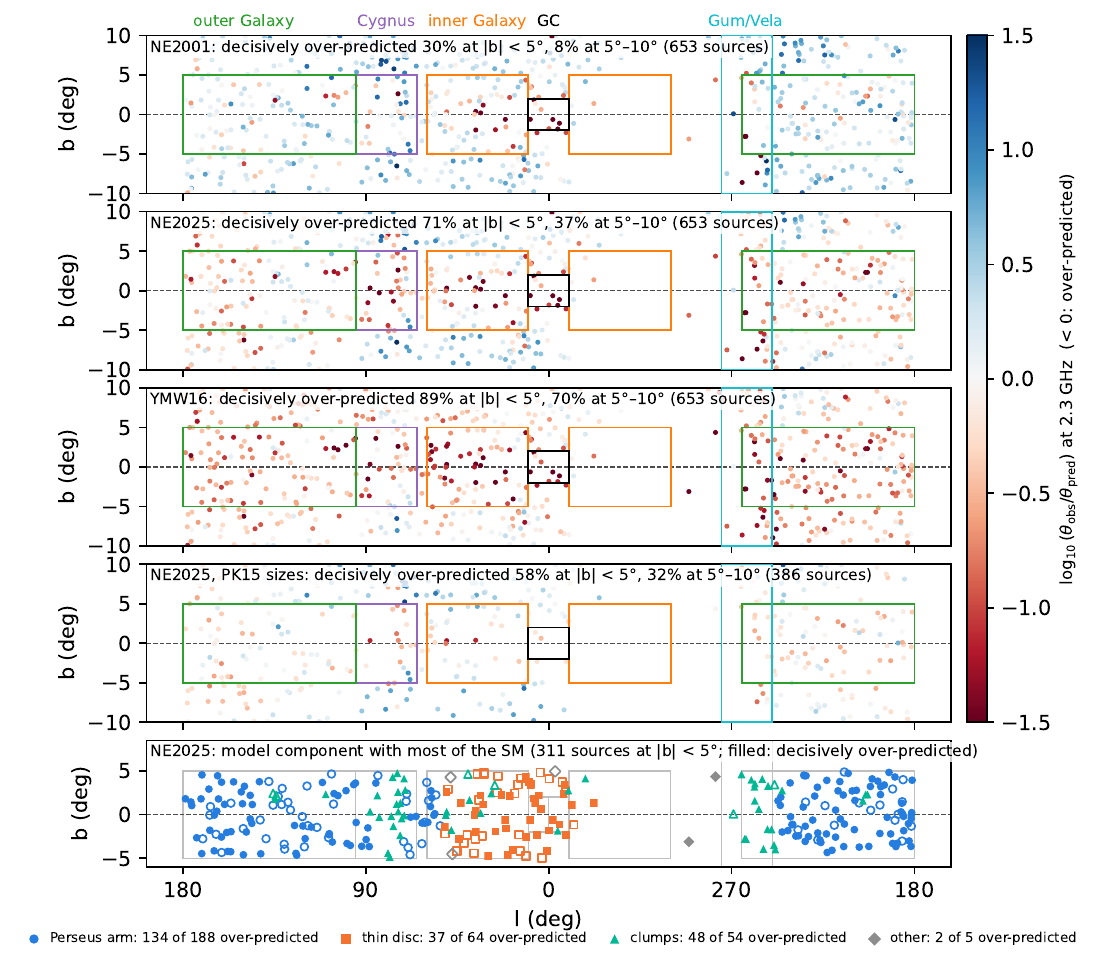}
\caption{Sky distribution of $\log_{10}\Ra$ at 2.3\,GHz for the 653 sources at $|b|<10^\circ$: \NEone{}, \NEtwo{} and YMW16 (Sect.~\ref{sec:models}) with the sizes used here, and \NEtwo{} with the sizes of \citet{Pushkarev15} for the 386 sources in both samples (fourth panel; that catalogue has no upper limits). Red: the model predicts more broadening than the observed size. The boxes are the regions of Table~\ref{tab:regions}. The labels give the decisive fractions of test (a) (Sect.~\ref{sec:method}) at $|b|<5^\circ$ and $5^\circ$--$10^\circ$. Bottom: for the 311 sources at $|b|<5^\circ$, the \NEtwo{} component that carries most of the SM of the sightline (Sect.~\ref{sec:where}); filled symbols are decisively over-predicted by \NEtwo{}, open symbols are not.}
\label{fig:sky}
\end{figure*}

\begin{table*}
\centering
\caption{Test (a): median $\Ra$ and fraction of decisively over-predicted sources ($f_{\rm over}$) by region, for the models and size catalogues of Fig.~\ref{fig:sky}.} %
\label{tab:regions}
\small\setlength{\tabcolsep}{3.5pt}
\begin{tabular}{lrccccccrcc}
\hline\hline
 & & \multicolumn{2}{c}{\NEone{}} & \multicolumn{2}{c}{\NEtwo{}} & \multicolumn{2}{c}{YMW16} & \multicolumn{3}{c}{\NEtwo{}, PK15 sizes}\\
Region & $n$ & med $\Ra$ & $f_{\rm over}$ & med $\Ra$ & $f_{\rm over}$ & med $\Ra$ & $f_{\rm over}$ & $n$ & med $\Ra$ & $f_{\rm over}$\\
\hline
GC, $|l|<10^\circ$, $|b|<2^\circ$ & 8 & 0.02 & 1.00 & 0.02 & 1.00 & 0.04 & 1.00 & 2 & 0.50 & 1.00\\
Inner Galaxy, $10^\circ<|l|<60^\circ$, $|b|<5^\circ$ & 63 & 1.22 & 0.35 & 0.57 & 0.54 & 0.16 & 0.87 & 31 & 1.10 & 0.39\\
Cygnus, $65^\circ<l<95^\circ$, $|b|<5^\circ$ & 32 & 1.50 & 0.28 & 0.29 & 0.81 & 0.36 & 0.75 & 16 & 0.37 & 0.81\\
Outer, $95^\circ<l<265^\circ$, $|b|<5^\circ$ & 184 & 1.60 & 0.24 & 0.51 & 0.76 & 0.25 & 0.92 & 112 & 0.66 & 0.62\\
Gum/Vela, $250^\circ<l<275^\circ$, $|b|<10^\circ$ & 38 & 2.65 & 0.32 & 0.24 & 0.89 & 0.15 & 0.92 & 21 & 0.55 & 0.86\\
\hline
All, $|b|<2^\circ$ & 123 & 1.48 & 0.31 & 0.44 & 0.75 & 0.22 & 0.91 & 65 & 0.57 & 0.71\\
All, $2^\circ<|b|<5^\circ$ & 188 & 1.44 & 0.29 & 0.51 & 0.69 & 0.26 & 0.87 & 111 & 0.80 & 0.50\\
All, $5^\circ<|b|<10^\circ$ & 342 & 2.65 & 0.08 & 1.31 & 0.37 & 0.46 & 0.70 & 210 & 1.36 & 0.32\\
Control, $10^\circ<|b|<20^\circ$ & 719 & 3.97 & 0.07 & 3.63 & 0.11 & -- & -- & 465 & 4.77 & 0.02\\
Control, $|b|>20^\circ$ & 300 & 7.15 & 0.01 & 10.04 & 0.01 & -- & -- & 185 & 13.24 & 0.01\\
\hline
\end{tabular}
\tablefoot{GC: Galactic Centre; med: median. YMW16 is computed only at $|b|<10^\circ$. For the sizes of \citet{Pushkarev15} (PK15; no errors or upper limits) a source counts as decisive if 1.2 times its size is below the prediction.}
\end{table*}

\subsection{The prior-free bound}\label{sec:bound}
Figure~\ref{fig:obspred} and Table~\ref{tab:regions} give the main result. In each panel of Fig.~\ref{fig:obspred}, a source below the line has a predicted broadening larger than its whole observed size, and the numbers in the upper right give the decisive fractions $f_{\rm over}$ for each latitude group. At $|b|<2^\circ$, \NEtwo{} decisively over-predicts 75\% of the sources, and the median source is 0.44 times the prediction. For \NEone{} the numbers are 31\% and 1.48. At $2^\circ<|b|<5^\circ$ the fractions are 69 versus 29\%, and at $5^\circ<|b|<10^\circ$ 37 versus 8\%. %

Figure~\ref{fig:sky} shows where on the sky the models fail; red marks sightlines on which the prediction exceeds the observed size. For \NEone{} the map is mostly blue and white, and at most 35\% of the sources in any region except the Galactic Centre are decisively over-predicted (Table~\ref{tab:regions}). For \NEtwo{} red fills the boxes of the outer Galaxy, Cygnus and Gum/Vela, and for YMW16 most of the band at $|b|<10^\circ$. The over-predicted sightlines are spread over the outer and inner Galaxy rather than concentrated in a few directions: in samples thinned to sources at least $1^\circ$ apart, $f_{\rm over}$ for \NEtwo{} stays at 0.70--0.71 (Sect.~\ref{sec:fwdres}). %
The over-prediction is largest in the regions that \NEtwo{} changed most \citep{ocker2026}: Cygnus (81\%), the outer Galaxy (76\%) and Gum/Vela (89\%). It is smaller towards the inner Galaxy (54\%). Towards the Galactic Centre both models predict about 50 times the observed sizes, but only 8 sources lie there. %
They lie 1.8--9.1$^\circ$ from Sgr~A*, far outside the $\lesssim0.2^\circ$ within which \citet{dexter2017} find the screen that broadens Sgr~A* and the Galactic Centre magnetar, and the Galactic Centre component of \NEtwo{} contributes nothing to their SM. Their predicted broadening comes from the thin disc (seven sources) or a clump (one), and the two models predict it to within 16\%. These sightlines therefore test the inner disc of both models, not the intense scattering around Sgr~A*. %
YMW16 over-predicts more than \NEtwo{} towards the inner and outer Galaxy and Gum/Vela, and slightly less towards Cygnus. The PK15 sizes give the same regional pattern for \NEtwo{} (Table~\ref{tab:regions}). %
The bottom panel of Fig.~\ref{fig:sky} gives the \NEtwo{} component that carries most of the SM on each sightline, which we discuss in Sect.~\ref{sec:where}.

Figure~\ref{fig:models}a shows the same comparison for the 311 sources at $|b|<5^\circ$ as cumulative distribution functions (CDFs) of $\log\Ra$: the height of each curve at the vertical line is the fraction of sources whose whole observed size is smaller than the prediction. The \NEtwo{} and YMW16 curves lie well to the left of the \NEone{} curve (median $\Ra$ 0.47 and 0.24). %

The direct bound of Sect.~\ref{sec:method} turns these sizes into a limit on the SM. For \NEtwo{} at $|b|<5^\circ$ the median of $\Ra^{5/3}$ is 0.29, and 0.39 with each size at its $2\sigma_\theta$ bound; the block bootstrap puts the one-sided 95\% upper limit of the latter at 0.51. From the sizes alone, without intrinsic sizes or a model of the SM distribution, the one-sided 95\% upper limit on the median ratio $\mathrm{SM}_{\rm real}/\mathrm{SM}_{\rm model}$ along these sightlines is therefore 0.51, a factor of about two below \NEtwo{}, and the measured sizes give 0.29, a factor of 3.5. This limit is conditional on the adopted catalogue errors and upper limits. For YMW16 the upper limit is 0.17, a factor of 5.9. The bound does not constrain \NEone{}, whose median bound lies 2.7 times above the model. %

\subsection{Controls and robustness}\label{sec:robust}

\begin{figure}
\centering
\includegraphics[width=0.65\columnwidth]{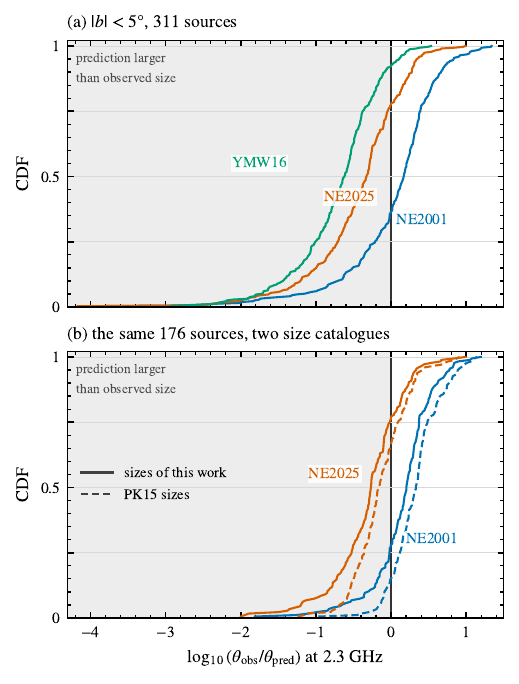}
\caption{Cumulative distribution functions (CDFs) of $\log_{10}\Ra=\log_{10}(\theta_{\rm obs}/\theta_{\rm pred})$ at 2.3\,GHz for $|b|<5^\circ$ (upper limits at their value). (a) \NEone{}, \NEtwo{} and YMW16 (Sect.~\ref{sec:models}) for all 311 sources. (b) \NEone{} and \NEtwo{} for the 176 sources also in \citet{Pushkarev15}, with the sizes used here (solid) and theirs (dashed). Left of the vertical line the model predicts more broadening than the whole observed size.}
\label{fig:models}
\end{figure}
We now ask whether the result could come from the test itself, from the VLBI data or from our analysis choices.

The control samples come first. At $|b|>20^\circ$ the decisive fractions are 0.01 for both models; because the predicted broadening there is negligible, this shows only that the test produces no spurious over-predictions where the prediction lies far below the observed sizes. At $10^\circ<|b|<20^\circ$ they are 0.07 (\NEone{}) and 0.11 (\NEtwo{}). %
A correct model with correct errors would give a few per cent, so we tested the errors directly. For every source with at least four epochs, we split the epochs at random into two halves, derived a size and an error for each half with the estimator of Sect.~\ref{sec:sizes}, and normalised their difference by the combined error. At S-band, 5.3\% of the 3358 sources differ by more than $2\sigma$ and 2.6\% in the direction of the test, against 4.6\% and 2.3\% for correct errors; at $10^\circ<|b|<20^\circ$ the numbers are 5.3\% and 2.5\%. The errors, which include the variability between epochs, are therefore not underestimated. %
The control-band fractions are instead what the forward model (Sect.~\ref{sec:fwd}) expects when the real SM scatters around the model: under H$_{\rm med}$ it predicts 0.03 for \NEone{} and 0.05 for \NEtwo{} and reproduces the observed distributions ($p=0.76$ and 0.07). Its best-fitting offset for \NEtwo{} there, $\mu=-0.45$, suggests that the model may be mildly too high at $10^\circ$--$20^\circ$ as well (Sect.~\ref{sec:disc_comp}). %

The split-epoch test checks only errors that change between epochs. A systematic error in the VLBI sizes would more likely depend on declination, which sets the $uv$ coverage of the VLBA, than on Galactic latitude. The latitude dependence is, however, the same north and south of the celestial equator: for \NEtwo{}, $f_{\rm over}$ is 0.71 and 0.84 at $|b|<2^\circ$, and 0.10 and 0.13 at $10^\circ$--$20^\circ$. At $|b|>20^\circ$, where scattering is negligible, $\log\Ra$ shows no trend with right ascension or declination (Spearman $|\rho|\le0.10$). Sources at $\delta<-30^\circ$ are observed at low elevation, and more of their sizes are ULs; without them, the fractions at $|b|<2^\circ$ and $2^\circ$--$5^\circ$ are 0.74 and 0.66. %
Nor do our analysis choices drive the result. With $k_{\rm s}=2.0$ instead of 2.2, the \NEtwo{} fractions at $|b|<2^\circ$, $2^\circ$--$5^\circ$ and $5^\circ$--$10^\circ$ are 0.79, 0.72 and 0.43, and with only the bands observed in at least three epochs, which reduces the effect of variability, they are 0.80, 0.67 and 0.38 (87 sources at $|b|<2^\circ$). %

We also repeated the test with the cut of \citet{koryukova2022}, keeping only the measurements whose uncertainty is below 50\% of the size (Sect.~\ref{sec:sizes}). The cut removes 37\% of the S-band measurements of the tested sources, and all of them for 393 sources, 73 of which lie at $|b|<5^\circ$. For the remaining sources, the \NEtwo{} fractions at $|b|<2^\circ$, $2^\circ$--$5^\circ$ and $5^\circ$--$10^\circ$ are 0.63, 0.55 and 0.28 (\NEone{}: 0.17, 0.07 and 0.01), and 0.03 at $10^\circ<|b|<20^\circ$. Most of the decrease comes from the removed sources: 69 of the 73 at $|b|<5^\circ$ are decisively over-predicted with all measurements, and their median S-band size is 0.10\,mas. For the sources that remain, the cut lowers the median relative uncertainty of the sizes from 22 to 13\% but raises some of the sizes (median ratio 1.03, 84th percentile 2.57). Even with the cut, \NEtwo{} is decisively over-predicted for most sources near the plane, and the difference from \NEone{} becomes larger. The cut weakens the bound on the median SM ratio of Sect.~\ref{sec:bound}, however: at $|b|<5^\circ$ its one-sided 95\% upper limit becomes 0.63 if the emptied sources are kept as upper limits at the resolution limit, and 1.0 if they are dropped, against 0.51 with all measurements. Most of the emptied cores are genuinely compact: of the 19 that belong to the subsample of Appendix~\ref{app:ownfits}, 13 also exclude the \NEtwo{} broadening in their visibilities. %
At X-band (median 8.67\,GHz, 1667 sources) the predicted broadening is smaller relative to the intrinsic size, so the bound is weaker, but the picture is the same: \NEtwo{} decisively over-predicts 27\% and 21\% of the sources at $|b|<2^\circ$ and $2^\circ$--$5^\circ$ (\NEone{}: 11\% and 7\%), and for at most 3 of the 717 sources at $10^\circ<|b|<20^\circ$. At most five sources per latitude bin are over-predicted at X-band but not at S-band, as expected if the model scattering amplitude, and not the S-band sizes, is at fault. %

A bias shared by all the sizes of one pipeline would pass all of these tests, so we repeated the test with the independently fitted PK15 sizes (Sect.~\ref{sec:sizes}). Of the 1270 sources in both samples, those resolved in both have median 2.3-GHz sizes 8\% larger than ours at $|b|<5^\circ$ and 13\% larger at $|b|>20^\circ$, so the two pipelines show no latitude-dependent difference. With their sizes and a 10\% error, \NEtwo{} decisively over-predicts 58\% of the 176 sources at $|b|<5^\circ$ (\NEone{}: 10\%), against 57\% (6\%) with the catalogue sizes of the same sources, counting only those resolved by our criterion (Sect.~\ref{sec:sizes}). Even with their sizes doubled the fractions are 30\% (2\%; Fig.~\ref{fig:models}b), whereas in the control bands they are at most 2\%. %

Both catalogues, however, fit circular Gaussians without beams, which treats anisotropic scattering and the resolution limit only approximately. We therefore fitted 100 randomly selected sources at $|b|<5^\circ$ with the visibility-domain code that we used for J1925+2106 (Appendix~\ref{app:fits}): an elliptical Gaussian core plus one to three circular jet components, their number chosen by the Bayesian information criterion, for the five most recent S-band epochs of each source (Appendix~\ref{app:ownfits}). Of 430 epochs, 425 give $\chi^2_\nu\le20$, which leaves 99 sources (median five epochs); an axis below the resolution limit of Eq.~(\ref{eq:lobanov}) for its data set is treated as a UL at that limit. %
Because scattering convolves the image with the kernel, the area-equivalent size $\sqrt{\theta_{\rm maj}\theta_{\rm min}}$ cannot be smaller than that of the kernel, whatever its anisotropy, and it is the size we use in test (a). Where both are resolved, it is 0.92 (0.76--1.24) times the catalogue size (22 sources), and 1.07 times at X-band. When an axis is unresolved, the result depends on the UL convention: the decisive fraction is 30\% if the UL is the size plus $2\sigma_\theta$ (which fails when a compact elongated core collapses to the axial-ratio bound) and 66\% if it is the resolution limit, against 72\% with the catalogue sizes (Appendix~\ref{app:ownfits}). We therefore tested directly in the visibilities whether the predicted broadening is allowed. Scattering broadens all the emission, so we refitted each epoch with the core and every jet component at least $\theta_{\rm pred}$ in size, using a global optimiser, and compared $\chi^2$ with that of the free fit; the test is calibrated by injecting the predicted kernel into each data set (3\% false exclusions per source; Appendix~\ref{app:ownfits}). \NEtwo{} then decisively over-predicts 65\% of the 99 sources (95\% interval for all 311: 0.57--0.72; 64\% with a stricter calibration per epoch, 62\% with a 20\% allowance for systematic size errors). Constraining the core alone gives 47\%. This is a lower bound, because a compact jet component can then carry the compact emission. %

Finally, a bound that needs no source model follows from the visibility amplitudes. A Gaussian kernel multiplies them by $\exp(-K\theta^2r^2)$, with $K=\pi^2/(4\ln2)$ and $r$ the baseline length in wavelengths, so if the intrinsic amplitude does not rise with baseline length, the ratio of short- to long-baseline amplitudes limits $\theta$ in each direction. We compare the 90th-percentile amplitude of the shortest 20\% of the baselines with the median amplitude, multiplied by 0.8 to allow for calibration errors, in four radial bins and six position-angle sectors of the longer half. In injection tests with Gaussian and Kolmogorov kernels and with scattered double sources the bound never fell below the size of the kernel (Appendix~\ref{app:ownfits}), but it remains a check under explicit assumptions (non-increasing intrinsic amplitude, Gaussian or Kolmogorov kernel, ensemble-average scattering) rather than a proof. %
For the same 100 sources, the bound lies below the \NEtwo{} prediction for 56\% if the scattering is isotropic, for 35, 22 and 14\% for axial ratios up to 1.5, 2 and 3, and for 9\% for any anisotropy (\NEone{}: 8\% and $\le$3\%). Without any fitting, more than half of these sightlines thus exclude isotropic \NEtwo{} broadening. For strongly anisotropic kernels the bound alone is not decisive, and the result rests on the fitted area-equivalent sizes. %

\subsection{Two-band separation and an independent estimate}\label{sec:kory}
Test (b) detects scattering in 23 of the 123 sources at $|b|<2^\circ$. For these, the median $\log_{10}(a/\theta_{\rm X})$ is $+0.51$ for \NEone{} and $-0.08$ for \NEtwo{}. Including the non-detections, the 84th-percentile or UL value of $a$ lies below the \NEtwo{} prediction for 78\% of the sources (\NEone{}: 37\%). %
Test (b), however, also detects scattering in 44 of the 719 control sources at $10^\circ<|b|<20^\circ$, where it should be negligible. Its detections therefore include false positives at the level of several per cent, from sources whose intrinsic index is steeper than the reference distribution. We use (b) only as supporting evidence. %
The (b) detections are by construction the most strongly scattered sightlines, so the agreement of \NEtwo{} with them does not extend to typical sightlines.

\citet{koryukova2022} list intrinsic and scattering sizes at 1\,GHz ($\theta_{\rm scat,1}$ for the latter) for 1411 AGN with at least three bands, fitted with $k_{\rm i}=1$ and $k_{\rm s}=2.01$ (their table~7). Both their method and test (b) detect scattering in 42 sources, and the amplitudes agree: for the 23 of them at $|b|<5^\circ$ the median $\log_{10}$ ratio (this work/theirs) is $+0.04$, with Spearman $\rho=0.62$. The different $k_{\rm s}$ alone accounts for $+0.07$\,dex at 2.3\,GHz. %
Their values give an independent test of the models. At $|b|<2^\circ$, the Kaplan--Meier median of $\log_{10}(\theta_{\rm scat,1}/\theta_{\rm X})$, which treats their entries below 0.1\,mas as upper limits \citep{feigelson1985}, is $+0.03$ for \NEone{} and $-0.53$ for \NEtwo{}, and $\theta_{\rm scat,1}$ lies below the prediction for 50 and 81\% of the sources; at $2^\circ<|b|<5^\circ$ the medians are $-0.08$ and $-0.50$. Of the sources at $|b|<5^\circ$ that test (a) finds over-predicted by \NEtwo{} and that appear in their table, 91\% also have $\theta_{\rm scat,1}$ plus twice its uncertainty below $\theta_{\rm X}$. %
Fixing $k_{\rm i}=1$ has a cost, however. Their method assigns significant scattering to 49 of the 91 sources at $|b|>20^\circ$ that overlap our model sightlines, and for 12\% of the sources resolved at S-band their fitted parameters predict more than twice the observed S-band size, J1925+2106 among them. %

How strongly a two-band separation depends on $k_{\rm i}$ is clearest for a single, well-observed source, so we examined one in detail: the blazar J1925+2106 ($l=55.6^\circ$, $b=2.3^\circ$), observed with VLBI at 2.3--86\,GHz for more than two decades (Appendix~\ref{sec:j1925}). With $k_{\rm i}$ fixed at 1, the size--frequency relation of its core gives a scattering detection at $8.3\sigma$; with $k_{\rm i}$ free within 0.5--1.5 the data need no scattering ($0.0\sigma$; 95\% upper limit 3.51\,mas at 1\,GHz) and prefer $k_{\rm i}=1.32$--1.44. Its area-equivalent core size equals the \NEtwo{} prediction (median ratio 1.00), so this sightline neither confirms nor rejects the model. A single source thus cannot test the model, and a two-band separation depends on an assumed $k_{\rm i}$, which is why our conclusions rest on the prior-free bound applied to the whole sample. %

\subsection{Patchiness and selection}\label{sec:fwdres}

\begin{figure*}
\sidecaption
\includegraphics[width=12cm]{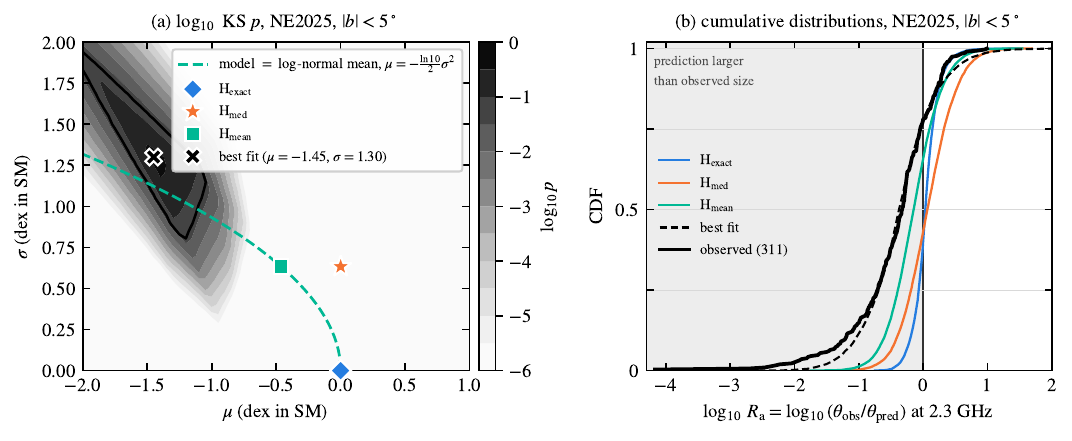}
\caption{Forward model for \NEtwo{} at $|b|<5^\circ$ (311 sources). (a) KS $p$-value of the simulated against the observed $\log\Ra$ distribution over the median offset $\mu$ and log-normal spread $\sigma$ of the SM (both in dex), without a detectability cut. The black contour is $p=0.05$; the markers are the three reference hypotheses (H$_{\rm med}$ is the pulsar calibration of \NEtwo{}) and the highest $p$ on this grid, at $(\mu,\sigma)=(-1.45,1.30)$ (the bootstrap fit to the full sample, which minimises the KS distance on a coarser grid, gives $-1.50$, 1.40); the dashed line is where the model equals the log-normal mean. (b) CDFs of the observed $\log\Ra$ and of the simulations for the three hypotheses and the best fit.}
\label{fig:fwd}
\end{figure*}

\begin{table*}
\centering
\caption{Forward model for the sources at $|b|<5^\circ$ (Sect.~\ref{sec:fwd}).} %
\label{tab:fwd}
\small\setlength{\tabcolsep}{3pt}
\begin{tabular}{lccc}
\hline\hline
 & \NEone{} & \NEtwo{} & YMW16\\
\hline
H$_{\rm exact}$ & $<10^{-10}$ / $<10^{-10}$ & $<10^{-10}$ / $<10^{-10}$ & $<10^{-10}$ / $<10^{-10}$\\
H$_{\rm med}$ & $7\times10^{-6}$ / $1\times10^{-3}$ & $<10^{-10}$ / $<10^{-10}$ & $<10^{-10}$ / $<10^{-10}$\\
H$_{\rm mean}$ & $1\times10^{-4}$ / $4\times10^{-5}$ & $<10^{-10}$ / $3\times10^{-10}$ & $<10^{-10}$ / $<10^{-10}$\\
mean, free $\sigma$: $\sigma$ at $p>0.05$ & none & 1.0--1.1 & 1.2--1.3\\
$\mu$, block bootstrap (16--84\%) & $-0.60$ ($-0.80$, $-0.40$) & $-1.40$ ($-1.60$, $-1.20$) & --\\
$\sigma$, block bootstrap (16--84\%) & 1.30 (1.10, 1.50) & 1.30 (1.10, 1.50) & --\\
best ($\mu$, $\sigma$) & ($-0.60$, 1.30) & ($-1.45$, 1.30) & ($-1.85$, 1.35)\\
$\mu$ ($p>0.05$) & $-1.25$ to $-0.30$ & $\le-1.05$ & $\le-1.55$\\
$\mu$ ($p>0.05$), $\theta_{\max}=20$ & $-0.65$ to $0.00$ & $-1.55$ to $-0.75$ & $-1.90$ to $-1.20$\\
\hline
\end{tabular}
\tablefoot{Nominal KS $p$-values of the reference hypotheses without a detectability cut and with $\theta_{\max}=20$\,mas applied per direction (values below $10^{-10}$ are not meaningful once systematics matter and are not given); the spreads for which the model as the log-normal mean is not rejected (no cut); the block-bootstrap median and 16--84\% range of the best-fitting $\mu$ and $\sigma$ (no cut; not computed for YMW16); the best grid point; and the range of $\mu$ allowed at a nominal $p>0.05$ for some $\sigma\le2$. For YMW16, H$_{\rm med}$ and H$_{\rm mean}$ use $\sigma=0.83$\,dex, its $\tau$--DM scatter of an order of magnitude. The PK15 sizes have no errors or upper limits, so the forward model is not applied to them.}
\end{table*}

The forward model first has to reproduce the data where the models should be right. In the control band $10^\circ<|b|<20^\circ$ it does so under H$_{\rm med}$ ($p=0.07$ for \NEtwo{} and 0.76 for \NEone{}). %
At $|b|<5^\circ$, in contrast, all three reference hypotheses are rejected for \NEtwo{}, H$_{\rm mean}$ included ($p<10^{-10}$ without and $3\times10^{-10}$ with a 20-mas cut; Fig.~\ref{fig:fwd} and Table~\ref{tab:fwd}). The rejection of H$_{\rm mean}$ depends on the pulsar spread, however. Along the line where \NEtwo{} is the mean SM, the nominal $p$ exceeds 0.05 for $\sigma=1.0$--1.1\,dex (largest $p=0.19$; with $\theta_{\max}=20$\,mas only $\sigma=1.0$, $p=0.17$). The same holds for YMW16 with $\sigma=1.2$--1.3, but not for \NEone{}, which fails as a mean model for every spread ($p<10^{-3}$). %
The data therefore fix the median SM much better than the mean. A larger $\sigma$ allows a more negative $\mu$, so the acceptable fits lie along a narrow valley in the ($\mu$, $\sigma$) plane (Fig.~\ref{fig:fwd}), and only the upper end of $\mu$ is well constrained. On the grid the allowed region ends at $\mu=-1.05$ without a cut and $-0.75$ with $\theta_{\max}=20$\,mas, a median SM 11 or 5.6 times below \NEtwo{}; these are edges at a nominal threshold, not confidence limits. The best fit on the grid is $(\mu,\sigma)=(-1.45,1.30)$, and the block bootstrap gives $\mu=-1.40$ (16--84\%: $-1.60$ to $-1.20$; 95\%: $-1.90$ to $-1.00$) and $\sigma=1.30$ (1.10--1.50), so the best fits place the median SM 16--40 times below \NEtwo{}. The bootstrap follows the best-fitting point along the valley, so its intervals are narrower than the region allowed on the grid. Three numbers thus describe the offset, and only one is a confidence limit: the sizes alone give a 95\% upper limit of 0.51 on the median ratio, a factor of about two (Sect.~\ref{sec:bound}), whereas 16--40 times for the best fits and 11 times (5.6 with the cut) at the nominal edge of the grid describe the scale favoured by the log-normal model. The mean of the fitted log-normal lies $10^{0.56}$ times above \NEtwo{} (16--84\%: $10^{0.19}$--$10^{1.05}$) and below it in 6\% of the resamples. This statement concerns the free fits. Whether the mean reading itself fits cannot be calibrated, because even the free fit is rejected when the sightlines are treated as independent (Sect.~\ref{sec:fwd}). Along the mean line the smallest KS distance is 0.062, against 0.052 for the free fit. \NEtwo{} as a model of the mean SM is therefore disfavoured relative to the free fit but not excluded. %
\NEone{} needs a smaller offset, $\mu\le-0.30$ without a cut, a factor of 2.0 at the nominal edge, and none with the 20-mas cut ($\mu\le0.00$); the bootstrap gives $\mu=-0.60$ (16--84\%: $-0.80$ to $-0.40$; 95\%: $-1.10$ to $-0.20$), a median SM 2.5--6 times below the model for the best fits. YMW16 needs $\mu\le-1.55$. %

The size cuts tested do not remove this offset. Only 13\% of the \NEtwo{} predictions at $|b|<5^\circ$ (22\% at $|b|<2^\circ$) exceed 20\,mas, and even a hard cut at 10\,mas removes only 16--26\% of the simulated sources at $|b|<5^\circ$. With that cut the hypotheses with the pulsar spread are still rejected (H$_{\rm med}$ $p=1\times10^{-21}$, H$_{\rm mean}$ $6\times10^{-6}$), although the allowed offset shrinks, as above. Detectability by correlated flux density is not modelled (Sect.~\ref{sec:fwd}), so these statements hold for the AGN that VLBI detects. %
The catalogue itself shows no sign of such losses. If strong broadening removed sources at S-band while they stayed compact at X-band, the fraction of sources with an X-band but no S-band size would rise towards the plane. It is $0.653\pm0.025$ at $|b|<2^\circ$, compared with 0.698 at $|b|>20^\circ$, whereas losing an extra 10\% of the sources at S-band would give 0.728. This fraction also depends on which bands each observing programme used, so it is a consistency check rather than a measurement. %

Besides the block bootstrap, we thinned the sample to sources at least $1^\circ$ or $3^\circ$ apart, in five random orders each, and repeated the analysis. At $1^\circ$ (269--271 sources), $f_{\rm over}$ for \NEtwo{} stays at 0.70--0.71 and H$_{\rm mean}$ is rejected at $p\le1.3\times10^{-8}$. At $3^\circ$ (134--140 sources), $f_{\rm over}$ is 0.67--0.75 and H$_{\rm mean}$ is still rejected at $p\le1.2\times10^{-3}$. The size of the offset is less certain. With $3^\circ$ thinning, the upper end of the allowed $\mu$ is $-0.80$ to $-1.05$ without a cut and $-0.55$ to $+0.10$ with $\theta_{\max}=20$\,mas, so one of the five thinned samples with the cut needs no offset. The population model alone therefore does not guarantee an offset in every variant; the direct bound, which needs neither the model nor independent sightlines, does. For \NEone{}, all five samples thinned to $3^\circ$ allow $\mu\ge0$ with the cut (up to $+0.50$), so its smaller offset is less secure. %

If the plane cores are intrinsically larger than the high-latitude templates (Sect.~\ref{sec:fwd}), less of their size is left for scattering. With the template sizes multiplied by $f=1.2$ and 1.4, the best fit for \NEtwo{} moves to $\mu=-1.60$ and $-1.70$ at the same $\sigma=1.30$, and the upper end of the allowed $\mu$ to $-1.15$ and $-1.20$ ($-0.85$ and $-1.00$ with $\theta_{\max}=20$\,mas); with $f=2.0$ it is $-1.35$. The offset of the median grows, so the values above are conservative in this respect. The mean reading becomes easier: along the mean line, spreads of 1.0--1.2\,dex ($f=1.2$), 1.1--1.3\,dex ($f=1.4$) and 1.3--1.6\,dex ($f=2.0$) fit, with $p$ up to 0.55 at $f=1.4$. For \NEone{} the mean reading, rejected with the high-latitude templates, is allowed for $f\ge1.4$ ($\sigma=0.7$--0.8\,dex at $f=1.4$, $p\le0.07$). The fitted spread of \NEtwo{} changes little up to $f=1.4$, but the choice between the median and the mean readings depends on the intrinsic sizes of the plane sources. %

\subsection{Location of the excess along the sightline}\label{sec:where}
Test (a) uses the integral over the whole sightline and therefore does not locate the excess. To locate it, we recomputed \NEtwo{} for the 311 sightlines at $|b|<5^\circ$, integrated only to 8\,kpc and to 2\,kpc, and repeated the test with these partial predictions. The median fraction of SM from beyond 8\,kpc is zero, and with only the SM to 8\,kpc test (a) still finds 69\% decisive over-predictions (71\% for the full path). The median fraction from beyond 2\,kpc is 0.85, and the SM within 2\,kpc alone is over-predicted for 33\% of the sources. %
Removing the nearest 2\,kpc of the model entirely does not remove the excess either: with only the SM between 2 and 8\,kpc, 57\% of the sources are still decisively over-predicted. %
No correction confined to the near side or to the far side of the Galaxy can therefore remove the over-prediction, and the model SM that violates the bound lies mostly at 2--8\,kpc. This does not locate the excess, because a uniform rescaling of the whole model would remove it as well, but it shows where the model would have to change if the nearby medium is correct.

To see which parts of the model carry the excess, we split the \NEtwo{} SM of each sightline into its components (thick and thin disc, each spiral arm, clumps, voids, local interstellar medium and Galactic Centre), with the density functions and weights of \texttt{mwprop}; the sum reproduces the total SM to a median ratio of 1.000 (5--95\%: 0.97--1.03). On the 221 over-predicted sightlines, a median 96\% of the SM comes from arm 4, which \citet{ocker2026} identify as the Perseus arm; it lies outside the solar circle (SM-weighted galactocentric radius 10.3\,kpc) at a median distance of 3.8\,kpc. Towards the outer Galaxy the share is 98\%. Towards Cygnus and Gum/Vela the clumps dominate instead (97 and 94\%), and towards the inner Galaxy the thin disc (64\%). The bottom panel of Fig.~\ref{fig:sky} shows the dominant component of each sightline. Removing arm 4 alone would let 56\% of the over-predicted sources pass test (a), 81\% towards the outer Galaxy, whereas dividing the whole model by two would let 21\% pass. On the 104 sightlines (every third) that we also split for \NEone{}, arm 4 carries a median 12 times the SM of the corresponding \NEone{} arm. This is what the refit predicts: the peak density of arm 4 rose by a factor of 3.7 and its fluctuation parameter fell from 5 to 3.7 \citep[][table~1]{ocker2026}, so its SM rose by $3.7^2\times3.7/5\approx10$. %

\section{Discussion}\label{sec:discussion}

\subsection{Offset of the typical sightline}\label{sec:disc_offset}
\NEtwo{} predicts too much broadening for the typical compact AGN that VLBI detects near the plane. At $|b|<5^\circ$ the median observed size is 0.47 times the prediction, and from the sizes alone the one-sided 95\% upper limit on the median ratio of the true to the model SM along these sightlines is 0.51, a factor of about two (Sect.~\ref{sec:bound}). The descriptive forward model favours about an order of magnitude (Sect.~\ref{sec:fwdres}). On a single sightline at $b=0.74^\circ$, \citet{miller2026} also find the \NEtwo{} extragalactic prediction larger than the VLBA size of a Galactic radio transient. \NEone{} comes much closer to the data. Its best fits put the median SM 2.5--6 times below the model, but the direct bound, the detectability cut and the thinned samples do not require this offset. The scattering sizes of \citet{koryukova2022} give a median offset of only $+0.03$\,dex in $\theta$ at $|b|<2^\circ$ (Sect.~\ref{sec:kory}), in line with their finding that \NEone{} agrees on average with their sizes for sightlines through the plane. %

How large the offset is depends on what \NEtwo{} is taken to describe, and the data do not decide this. If the model describes the median SM, the forward model puts it about ten times too high; it could instead describe the mean SM of a medium much patchier than pulsars indicate. With the amplitude-equivalent pulsar spread of 0.63\,dex both readings fail. With a spread of 1.0--1.1\,dex (1.1--1.3\,dex for plane cores 1.4 times larger) the mean reading reaches a nominal $p>0.05$ at $|b|<5^\circ$, and the best-fitting log-normal even has a mean above \NEtwo{}, although the mean line fits worse than the free fit and no absolute calibration is possible (Sect.~\ref{sec:fwdres}). Two observations make the mean reading less natural, without excluding it. Along the line where \NEtwo{} is the mean, no spread reaches a nominal $p$ above 0.044 for the sources at $5^\circ$--$10^\circ$ or $10^\circ$--$20^\circ$, whereas the median reading with the pulsar spread fits the control band, so the spread would have to grow towards the plane; with uncalibrated $p$-values this is only a hint. Moreover, plane-wave paths are longer than most pulsar paths and should average over more structure, which would narrow the spread rather than widen it. A wider spread would instead indicate that a few discrete screens, such as H\,\textsc{ii} regions or the clumps of the model, dominate the scattering on each sightline. A log-normal SM would then describe the medium poorly, and its mean would say little about a given sightline. Conversely, the pulsar spread is the scatter of the residuals of the pulsars used in the fit, and those pulsars favour strongly scattered sightlines (Sect.~\ref{sec:disc_psr}), so it may underestimate the true spread. The intrinsic sizes matter as well: if the plane cores are 1.4 times larger than the templates, as the 15-GHz sizes suggest, the mean reading fits better and becomes possible for \NEone{} too, while the median offset grows (Sect.~\ref{sec:fwdres}). In either reading, the \NEtwo{} prediction for a single sightline near the plane is uncertain by an order of magnitude in SM, and the typical sightline lies well below it. %

\subsection{Pulsar-calibrated scattering}\label{sec:disc_psr}
The three models differ in how their scattering was calibrated, and the over-prediction follows that difference. \NEone{} used the angular broadening of 94 extragalactic sources, and anticentre quasars set its thick disc \citep{NE2001}. \NEtwo{} refit the discs and arms with pulsar distances and pulsar scattering, and used AGN only for the Galactic Centre and Cygnus \citep{ocker2026}. YMW16, whose scattering is the pulsar $\tau$--DM relation (Sect.~\ref{sec:models}), decisively over-predicts 89\% of the sources at $|b|<5^\circ$ (median $\Ra=0.24$; Figs.~\ref{fig:obspred}, \ref{fig:sky} and \ref{fig:models}a; 80\% for a 50-kpc path, Sect.~\ref{sec:models}), as \citet{ocker2026} expected for a relation that is not meant for extragalactic sources. Pulsar-calibrated scattering thus appears to over-predict plane-wave broadening. Two models are a thin basis for that conclusion, however, and the agreement of \NEone{} is not fully independent, because it was tuned on the broadening of extragalactic sources, some of them along the sightlines tested here. %

Two properties of a pulsar calibration could produce such a bias. Pulse-broadening times are measured most easily on strongly scattered sightlines, so a model tuned to the median of the measured $\tau$ may over-predict a typical sightline, and the scatter of those pulsars around the model may underestimate the spread between sightlines; the plane-wave sample has no such bias. In addition, pulse broadening weights the scattering material towards the middle of the pulsar path, whereas plane-wave broadening weights it uniformly (Sect.~\ref{sec:intro}). A model that puts the turbulence in the wrong place along pulsar paths can therefore reproduce $\tau$ and still predict the wrong broadening for an extragalactic source. \NEtwo{} reproduces $\tau$ but under-predicts $\theta_{\rm d}$ for the Galactic Centre pulsars \citep[][table~2]{ocker2026}, whose broadening arises in at least two screens at different distances \citep{dexter2017}, so the relation between the two observables in the model is not exact, whereas AGN constrain the plane-wave broadening directly. Selection, on the other hand, does not explain the offset: the size cuts we tested leave it in place, because \NEtwo{} predicts sizes that VLBI could still measure on most of these sightlines (Sect.~\ref{sec:fwdres}). Selection by correlated flux density could still remove some strongly scattered sources, so our statements concern the AGN that VLBI detects rather than every AGN behind the plane. A deep VLBA field at $l=28^\circ$--$36^\circ$ shows such sources at $|b|<1^\circ$, larger than \NEone{} predicts, whereas \NEone{} agrees with the sizes at $|b|>1^\circ$ \citep{pushkarev2026}. Few of our over-predicted sources lie in such a region: of the 221 at $|b|<5^\circ$, 182 lie at $|b|\ge1^\circ$, where the fraction is still 0.69, and 139 in the outer Galaxy, whereas only 13 lie at $|b|<1^\circ$ in the inner Galaxy. %

\subsection{Model components that carry the excess}\label{sec:disc_comp}
The decomposition of Sect.~\ref{sec:where} points to specific parts of the model. \NEtwo{} raised the peak densities of the Carina--Sagittarius and Perseus arms (arms 3 and 4) by factors of about 2 and 3.7 to reproduce pulsar DMs, while the single arm fluctuation parameter $F_a$ was refit to pulsar $\tau$ \citep{ocker2026}. Because SM scales as $F n_e^2$, the SM of the Perseus arm rose about tenfold relative to \NEone{}, and it now carries almost all of the SM on the over-predicted sightlines towards the outer Galaxy. If its extra DM comes from ionized gas with weak small-scale fluctuations, such as smooth H\,\textsc{ii} envelopes, the extra SM is not real. The parallax distances that calibrate the model lie mostly within 3\,kpc of the Sun, and the model is least certain beyond a few kiloparsecs in the plane \citep[][Sect.~3.1]{ocker2026}, where the Perseus arm lies on these sightlines (median 3.8\,kpc). A separate fluctuation parameter for this arm, fitted jointly to pulsar $\tau$ and AGN sizes, is therefore the most direct test: dividing the SM of all arms by four would let 31\% of the over-predicted sources pass test (a), and removing the Perseus arm 56\%. %

The pulsars give a first check of this idea. Of the 383 pulsars in the Australia Telescope National Facility (ATNF) Pulsar Catalogue \citep{manchester2005} with a measured $\tau$ and a DM within the model total, \NEtwo{} attributes more than half of the pulse-broadening-weighted SM to the Perseus arm for 22 (median share 0.81), taking the pulsar distances from the model DM. For them the median $\log_{10}(\tau_{\rm mod}/\tau_{\rm obs})$ is $+0.10$ ($+0.41$ for the 18 in the outer Galaxy), against $-0.02$ for the pulsars the arm does not affect (Mann--Whitney $p=0.23$). To test a change of this arm alone, we divided its fluctuation parameter by a factor $g$, which changes neither $n_e$ nor the DM distances. The AGN SM then scales by $1-q+q/g$, with $q$ the share of the arm in the plane-wave SM, and the pulsar $\tau$ by $(1-q_\tau+q_\tau/g)^{6/5}$, with $q_\tau$ its share in the pulse-broadening-weighted SM. For $g=3.7$ the decisive fraction at $|b|<5^\circ$ falls from 71 to 50\% (outer Galaxy: 76 to 43\%), the Perseus-dominated pulsars move from $+0.10$ to $-0.23$\,dex (outer: $+0.41$ to $-0.15$), and the rms of all 383 pulsar residuals changes from 0.757 to 0.760\,dex. Even $g=11$ moves the median of these pulsars by only 0.55\,dex, because the arm carries only part of their weighted SM, and the rms of all 383 becomes 0.770\,dex. Pulsar by pulsar, the absolute residual improves for 10 of the 18 outer pulsars (rms 0.74 to 0.70\,dex) and worsens for all four inner ones (rms of the 22: 0.87 to 0.90\,dex). Reducing the Perseus-arm turbulence by a factor of a few thus improves the agreement with the AGN, with little change in the global pulsar fit and a mixed effect on the pulsars that the arm dominates. It does not remove all violations: 28\% remain in the outer Galaxy for $g=11$ and 18\% for $g=50$, so other components, or the extent of the arm, must contribute too. The arm material on these pulsar paths lies at a median 2.5\,kpc, closer than on the AGN sightlines (3.8\,kpc), so the pulsars constrain mainly its near part. The sample is small, and the pulsar distances come from the model DM, as for part of the \NEtwo{} calibration. %

Towards Cygnus the clumps, not the arms, are at fault. The X-band test keeps only the largest excesses, and Cygnus stands out there: \NEtwo{} exceeds the whole observed size decisively for 15 of the 32 sources, and the median source is 0.79 times the prediction, whereas \NEone{} exceeds none (median $\Ra=7.49$). \NEtwo{} replaced the 16 \NEone{} clumps in this direction with three larger clumps whose scattering was fitted to 23 pulsars, and \citet{ocker2026} defer the comparison with quasar and fast radio burst scattering in this direction to future work. On the over-predicted Cygnus sightlines the clumps carry a median 97\% of the \NEtwo{} SM, and removing them would let half of these sources pass test (a); the same holds for Gum/Vela (94\%, 46\%). Two pulsar scattering studies towards the Gum Nebula also find that \NEtwo{} over-predicts the pulse broadening there \citep{yu2026,lee2026}, and \citet{lee2026} attribute this to the Gum I and Vela clumps. The \NEone{} clumps were tuned to the angular broadening of background quasars, so the agreement of \NEone{} there is not an independent test. %
The excess need not be confined to the arms and clumps that dominate near the plane. At $10^\circ$--$20^\circ$ the best-fitting offset for \NEtwo{} is $\mu=-0.45$, with $\mu=0$ still allowed (Sect.~\ref{sec:robust}), so the model may be mildly too high off the plane as well, although the evidence is weak and our decomposition covers only $|b|<5^\circ$. %

These possibilities lead to concrete tests: fitting a separate $F$ for each arm, or for clumps, jointly to pulsar $\tau$ and AGN sizes; and repeating test (a) at L-band, where the scattering part is larger, with beam-aware fits such as those of Sect.~\ref{sec:robust} for the whole sample. The mid-frequency telescope of the Square Kilometre Array (SKA-Mid) is expected to find many more pulsars towards the Galactic Centre, whose scattering will probe the turbulence there \citep{abbate2025}, and VLBI that includes SKA-Mid and a continental African network would add the north--south baselines that the global VLBI network now lacks \citep{bempongmanful2026}. Together they could measure the pulse broadening of pulsars and the angular broadening of pulsars and AGN along the same southern sightlines, where our sample has its poorest coverage (Sect.~\ref{sec:robust}), and so locate the turbulence along the path. AGN core sizes are a constraint that \NEtwo{} does not yet use, and because the test is prior-free, it can be applied to any future model.

\subsection{Limitations}\label{sec:disc_lim}
The catalogue sizes are circular Gaussians without beams or signal-to-noise ratios, so anisotropic scattering and the resolution limit are treated only approximately. The beam-aware elliptical fits of this work for a random plane subsample reproduce the result, and the visibility bound, which needs no source model, supports it for isotropic or mildly anisotropic scattering under the assumptions stated in Sect.~\ref{sec:robust}; a strongly anisotropic kernel is constrained only by the fits. Sources at $\delta<-30^\circ$ have poorer VLBA coverage, but excluding them leaves the result unchanged (Sect.~\ref{sec:robust}). Refractive substructure \citep{johnson2015} can add power on long baselines where the ensemble-average visibility has already fallen, which would make strongly scattered cores look smaller and the visibility bound too tight. \citet{koryukova2026} find it consistent with the data for 9 of 1074 AGN with steep size--frequency relations, but that search has its own selection and sensitivity and does not measure how often it affects our statistic. Seven of their nine candidates are among our 311 sources at $|b|<5^\circ$, and four of them are over-predicted by \NEtwo{}; without them the fraction is 0.71, and the calibrated beam-aware test on the subsample, which contains one of them, gives 0.64 instead of 0.65. %

The PK15 sizes are an independent fit, not independent data: both catalogues rest on the same VLBA survey observations. Two-component fits can also have several minima, as our own fits show (Appendix~\ref{app:ownfits}); nested sampling explores them better than local least squares, and the agreement of the two catalogues (Sect.~\ref{sec:robust}) limits the effect, but we cannot exclude it for individual sources. The YMW16 broadening assumes a uniform scattering medium along the path, and its $\tau$--DM relation is not meant for extragalactic sources \citep{ocker2026}, so it is a reference rather than a competing model. The forward model treats the SM spread as log-normal and independent between sightlines. It reproduces the control band, but a simulation calibration shows that the sightlines do not behave as independent log-normal draws, so its $p$-values only rank hypotheses (Sect.~\ref{sec:fwd}). Its template intrinsic sizes come from high-latitude sources, whereas the 15- and 24-GHz cores near the plane are 1.2--1.4 times larger; larger templates increase the median offset and ease the mean reading (Sect.~\ref{sec:fwdres}). Finally, the regional statistics rest on tens of sources.

\section{Conclusions}
We have tested the extragalactic angular-broadening predictions of \NEtwo{}, \NEone{} and YMW16 with the 2.3-GHz core sizes of 1672 AGN. The test needs no assumption about the intrinsic, unscattered size of the cores: scattering can only enlarge a source, so the predicted Galactic broadening cannot exceed the whole observed size. \NEtwo{} violates this bound by more than twice the size uncertainty ($2\sigma_\theta$) for 75\% of the sources at $|b|<2^\circ$ and 69\% at $2^\circ$--$5^\circ$, against 31 and 29\% for \NEone{} and at most 11\% in both control bands at $|b|>10^\circ$, where the predicted broadening is small and a correct model should rarely fail. %
The result does not depend on the frequency index $k_{\rm s}$ assumed for the scattering size ($\theta\propto\nu^{-k_{\rm s}}$), on the number of epochs or on the observing band. The size errors pass a split-epoch test: sizes derived from two random halves of the epochs of each source agree as well as their errors predict. A source broadened by Kolmogorov turbulence does not have an exactly Gaussian image, and a Gaussian fitted to it comes out larger than the predicted width, which makes the test conservative. The independently fitted core sizes of \citet{Pushkarev15} give 58\% at $|b|<5^\circ$, against 57\% with the resolved catalogue sizes of the same sources, and the scattering sizes of \citet{koryukova2022} agree. For a random subsample of 99 sources, representative of the 311 at $|b|<5^\circ$, we refitted the visibilities and tested whether the data allow the core and every jet component to be at least as large as the predicted broadening, with a likelihood-ratio test calibrated by injecting the predicted broadening into each data set. The data exclude it for 65\% (57--72\% at 95\% for all 311; 64\% with a stricter calibration per epoch, 47\% if only the core is constrained), and a bound from the visibility amplitudes alone, without any model fit, excludes isotropic \NEtwo{} broadening for 56\%.

The size of the offset depends on what is assumed. From the sizes alone, the one-sided 95\% upper limit on the median ratio of the true to the \NEtwo{} SM along these sightlines is 0.51, a factor of about two. A descriptive forward model, which simulates the observed sizes from the intrinsic sizes of high-latitude cores and a log-normal distribution of the SM around the model, favours about an order of magnitude: 16--40 times for the best fits, with a spread of about 1.3\,dex in SM between sightlines. The nominal edge of the allowed region lies at 11 times (5.6 when sightlines predicted above 20\,mas are excluded), one of the samples thinned to well-separated sources needs no offset with that cut, and intrinsically larger plane cores would increase the offset. \NEtwo{} may represent either the typical (median) SM of a sightline or the mean over many sightlines, which rare strongly scattered paths raise above the median, and the mean is much less constrained. With the spread of the pulsars used to calibrate the model, \NEtwo{} fails in both readings, but for a spread of 1.0--1.3\,dex it could describe the mean, although that reading fits worse than the free fit. For \NEone{} the best fits put the median SM 2.5--6 times below the model, an offset that the direct bound and several variants do not require.

Pulsar-calibrated scattering tends to over-predict: the YMW16 $\tau$--DM relation, an empirical relation between the pulse broadening and the dispersion measure of Galactic pulsars, does so for 89\% of the sources at $|b|<5^\circ$ (80\% for a 50-kpc path), whereas \NEone{}, which used extragalactic sizes in its calibration, over-predicts much less. On the sightlines over-predicted by \NEtwo{}, a median 96\% of the model SM comes from the Perseus arm, whose SM is about ten times that of \NEone{}, and towards Cygnus and Gum/Vela most of it comes from clumps, the compact regions of enhanced turbulence in the model; no correction confined to the nearest 2\,kpc removes the excess. Dividing the fluctuation parameter of the Perseus arm alone, which sets the strength of the turbulence relative to the electron density, by 3--5 lowers the over-predicted fraction towards the outer Galaxy from 76\% to 52 and 38\%, respectively, while the rms of $\log_{10}(\tau_{\rm mod}/\tau_{\rm obs})$ for 383 pulsars changes from 0.757 to 0.759--0.762\,dex; on the 22 pulsars that the arm dominates the effect is mixed, with 10 of the 18 in the outer Galaxy improving and the four inner ones worsening. The remaining violations require changes elsewhere in the model.

The blazar J1925+2106 shows why the bound is needed (Appendix~\ref{sec:j1925}). Its core size changes with frequency both through scattering and through the structure of the jet itself, as $\nu^{-k_{\rm i}}$, and the two parts can be separated only if the intrinsic index $k_{\rm i}$ is assumed. Fixing $k_{\rm i}=1$, the value for the self-absorbed core of a conical jet, yields a significant scattering detection, whereas with a free index ($k_{\rm i}\approx1.4$) the data need no scattering but do not exclude it. Its area-equivalent core size, the geometric mean of the major and minor axes, equals the \NEtwo{} prediction, so a single sightline cannot test the model, and only a sample can. Our statements concern the compact AGN that VLBI detects near the plane (Sect.~\ref{sec:disc_psr}). AGN core sizes are a constraint that \NEtwo{} does not yet use. Fitting the fluctuation parameters jointly to pulsar $\tau$ and AGN sizes, starting with a separate one for the Perseus arm, is the natural next step, and the prior-free test applies to any future model.\label{end:conclusions}

\begin{acknowledgements}
This research has made use of the Astrogeo database of calibrated VLBI data maintained by L.~Petrov, of data from the MOJAVE database maintained by the MOJAVE team \citep{lister2018}, of the VizieR catalogue access tool (CDS, Strasbourg, France), and of the \texttt{mwprop} \citep{ocker2024_ne2001p} and \texttt{pygedm} \citep{pygedm} packages. All input data are public: the catalogues of \citet{koryukova2022} and \citet{Pushkarev15} at CDS, the supplementary material of \citet{koryukova2022}, and the Astrogeo and MOJAVE visibilities. The per-source results are given in a table at the CDS.
\end{acknowledgements}

\begin{appendix}
\section{J1925+2106: why the bound is needed}\label{sec:j1925}

\begin{figure}
\includegraphics[width=0.85\columnwidth]{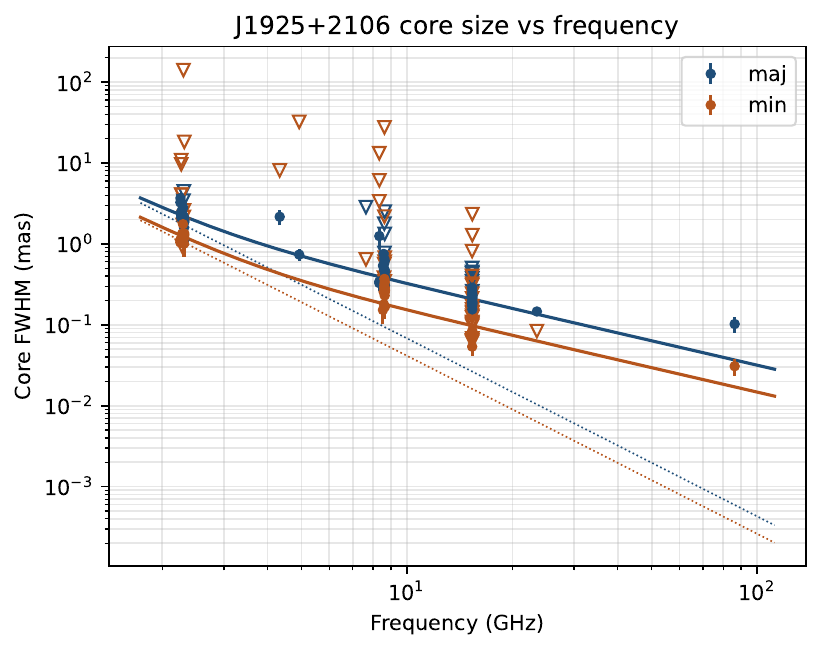}
\caption{Major- (blue) and minor-axis (orange) core sizes of J1925+2106 from visibility-domain fits to Astrogeo and MOJAVE data, with fits for $k_{\rm s}=2.2$, $k_{\rm i}=1$ (solid) and their scattering parts (dotted). Triangles are upper limits.}
\label{fig:j1925}
\end{figure}

J1925+2106 (PKS B1923+210; $l=55.6^\circ$, $b=2.3^\circ$) shows on a single source why the prior-free bound matters, and also what a single source cannot show. It is a blazar close to the plane that has been observed with VLBI for more than two decades, in Astrogeo at 2.3--86\,GHz and by the MOJAVE programme at 15\,GHz. We fitted elliptical Gaussian cores directly to the visibilities of all these data (Fig.~\ref{fig:j1925}; Appendix~\ref{app:fits}).

The S-band minor axis is constant from 1999 to 2021 at $1.236\pm0.048$\,mas ($\chi^2=10.1$ for 10 degrees of freedom, 11 epochs). %
In the other 10 S-band epochs the minor axis is unresolved. Four of them give ULs of 0.94--2.60\,mas, and the tightest (2023) lies below both the mean and the \NEtwo{} prediction. In the remaining six the axis collapses to the axial-ratio bound of the fit, and the UL (4--141\,mas) carries no information. The major axis follows the jet: in the 11 epochs with both axes resolved it lies within $20^\circ$ of the jet direction (position angle, PA, $76^\circ$) in ten, with a median offset of $+3.6^\circ$. The minor axis therefore runs across the jet, where blending with jet components affects it least. %

\NEtwo{} predicts 1.69\,mas at 2.3\,GHz, and the minor axis is $0.72\pm0.03$ times the prediction; 10 of the 11 epochs are below unity. For \NEone{} (0.93\,mas) the ratio is $1.32\pm0.05$. %
This does not make J1925+2106 evidence against \NEtwo{}, for two reasons. First, the minor axis bounds the scattering only if the kernel is isotropic. The area-equivalent size, which bounds it for any anisotropy (Sect.~\ref{sec:method}), is a median 1.66\,mas in the 11 epochs and equals the prediction (median ratio 1.00, range 0.75--1.30); the circular catalogue size, $1.90\pm0.20$\,mas, gives $\Ra=1.10$. An elongated kernel along the jet direction would therefore be consistent with \NEtwo{}, even though the alignment of the major axis with the jet suggests that the elongation is intrinsic. Second, the minor-axis ratio lies $9.8\sigma$ below unity in units of the measurement error, but only $0.38\sigma$ below it in units of the scatter of the real SM around the model ($0.6\times0.63=0.38$\,dex in $\theta$; Sect.~\ref{sec:fwd}). A single sightline cannot test a model with such scatter; only a sample can. %

\begin{figure}
\centering
\includegraphics[width=\columnwidth]{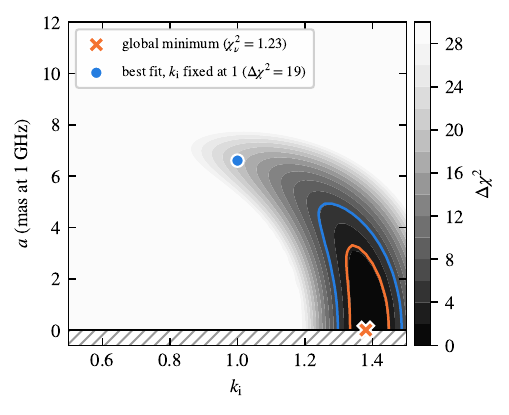}
\caption{J1925+2106, minor axis: $\Delta\chi^2$ of the size--frequency fit over the scattering size $a$ at 1\,GHz and the intrinsic index $k_{\rm i}$ ($k_{\rm s}=2.2$; the intrinsic size is optimised at each point; 72 epochs, 45 of them upper limits). Contours: $\Delta\chi^2=2.30$ and 6.18 (68 and 95\% for two parameters); the hatched strip ($a<0$) lies outside the grid. The cross marks the global minimum, at $a=0$ and $k_{\rm i}=1.38$ ($\chi^2_\nu=1.23$), the circle the best fit with $k_{\rm i}$ fixed at 1 ($\Delta\chi^2=19$ above the minimum). %
}
\label{fig:aki}
\end{figure}

A full fit of the size--frequency relation shows how much depends on the assumed $k_{\rm i}$. For the minor axis, fixing $k_{\rm i}=1$ gives a scattering amplitude $a=6.59$\,mas at 1\,GHz, detected at $8.3\sigma$. Letting $k_{\rm i}$ vary within 0.8--1.2 reduces this to $4.0\sigma$, and within 0.5--1.5 to $0.0\sigma$, with a 95\% upper limit of 3.51\,mas. These are profile-likelihood results: for each $a$ the intrinsic size and index are optimised, the significance is $\sqrt{\Delta\chi^2}$ at the boundary $a=0$ (one-sided), and the limit is where $\Delta\chi^2=2.71$. %
The map of $\Delta\chi^2$ over $a$ and $k_{\rm i}$ (Fig.~\ref{fig:aki}) shows why. The data prefer $k_{\rm i}=1.32$--1.44 with no scattering, and $k_{\rm i}=1$ is disfavoured by $\Delta\chi^2=19$ relative to that minimum; forcing $k_{\rm i}=1$ assigns the steep size--frequency relation to scattering. The detection therefore depends on the assumed intrinsic index, while the data still allow real scattering below the limit. The same happens in the catalogue of \citet{koryukova2022}: their table~7 gives $\theta_{\rm scat,1}=27.88$\,mas for this source, which predicts 5.32\,mas at 2.31\,GHz, against the observed $1.90\pm0.20$\,mas. %

\section{Visibility-domain core fits}\label{app:fits}

\begin{figure*}
\centering
\includegraphics[width=\textwidth]{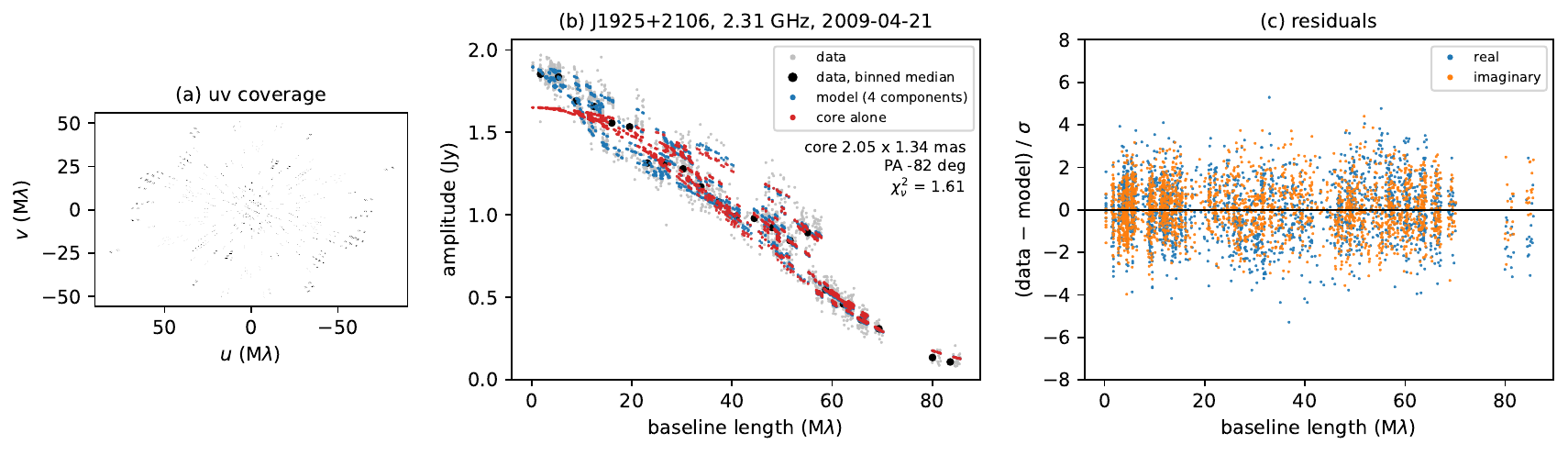}
\caption{Core fit of one S-band epoch of J1925+2106 (2009-04-21). (a) $uv$ coverage. (b) Visibility amplitudes (grey; black: binned medians), the full model with four components (blue) and the elliptical core alone (red). (c) Residuals of the real and imaginary parts in units of the rescaled noise.}
\label{fig:fitexample}
\end{figure*}

The core sizes of J1925+2106 (Appendix~\ref{sec:j1925}) and of the subsample of Appendix~\ref{app:ownfits} were fitted directly to the calibrated Astrogeo and MOJAVE visibilities rather than to images, so that the size and its error do not depend on a restoring beam or on deconvolution. %
We form Stokes~I from the right- and left-hand circular correlations (RR and LL), or use the single parallel hand present in many Astrogeo files, and keep each intermediate-frequency band (IF) at its own frequency. The archival weights can be wrong by up to a factor of $10^6$, so we rescale them to match the scatter of adjacent visibilities on the same baseline, and we average to 60\,s per baseline and IF. %
The model is an elliptical Gaussian core plus $N-1$ circular Gaussian components for the jet,
\begin{eqnarray}
V(u,v)&=&S_0\,e^{-K(\theta_{\rm maj}^2u'^2+\theta_{\rm min}^2v'^2)}\,e^{2\pi i(ux_0+vy_0)}\nonumber\\
&&+\sum_{j=1}^{N-1}S_j\,e^{-K\theta_j^2(u^2+v^2)}\,e^{2\pi i(ux_j+vy_j)},
\end{eqnarray}
with $(u,v)$ the baseline coordinates in wavelengths, $S_0$ and $S_j$ the flux densities, $(x_0,y_0)$ and $(x_j,y_j)$ the positions and $\theta_j$ the FWHM of the components, $K=\pi^2/(4\ln2)$ for FWHM sizes, and $(u',v')$ the baseline projected on the major and minor axes of the core. We fit it by weighted least squares on the real and imaginary parts with an analytic Jacobian, from three starting points with the core size scaled by 0.3, 1 and 3, and refit once after removing visibilities more than $8\sigma$ from the model. Errors come from the covariance matrix scaled by $\chi^2_\nu$. %
We fit $N=2$, 3 and 4 and keep the model with the lowest Bayesian information criterion, $\chi^2+k\ln(2N_{\rm vis})$, with $N_{\rm vis}$ the number of visibilities and $k=6+4(N-1)$ the number of free parameters. Half the range of each axis over the three models is added in quadrature to its formal error, and fits with $\chi^2_\nu>20$ are discarded. %
An axis is resolved if it exceeds three times its error and the limit $\theta_{\rm lim}$ of Eq.~(\ref{eq:lobanov}), where $R$ is the signal-to-noise ratio of the core and $b=0.7/r_{95}$ approximates the beam from the 95th percentile $r_{95}$ of the baseline lengths. Otherwise the axis is a UL (Appendix~\ref{app:ownfits}). Epochs are combined per band as in Sect.~\ref{sec:sizes}. %
Figure~\ref{fig:fitexample} shows one fit, with residuals that are flat in baseline length. We made a diagnostic plot of this kind for every fit, inspected a sample of them, and checked all 949 selected fits that enter the results with an automatic test. Refitting reproduces every core axis to within 2\%. On the longest 20\% of the baselines, which constrain the core size, we compared the data projected on the model phase, which carries no noise bias, with the model amplitude, and converted any mismatch into the change of the area-equivalent core size that it implies. No fit has a significant ($>3\sigma$) mismatch that would make the core more than 10\% larger. The 16 significant mismatches above 10\% all imply a more compact core, which cannot weaken test (a). In the cases we inspected, the 71 fits with $\chi^2_\nu$ between 5 and 20 owe their high $\chi^2_\nu$ to jet structure on short baselines that the few-component model does not reproduce, and their median implied size change is 1.7\%. %

\begin{table*}
\caption{Recovery of injected cores with the $uv$ coverage and noise of two S-band epochs of J1925+2106.} %
\label{tab:recovery}
\small\setlength{\tabcolsep}{4pt}
\begin{tabular}{lcccc}
\hline\hline
Template epoch & Injected core (mas) & $\theta_{\rm maj}$ (mas) & $\theta_{\rm min}$ (mas) & resolved (maj / min)\\
\hline
2009-04-21 (1.65\,Jy, 85\,M$\lambda$, $\theta_{\rm lim}=0.052$) & $2.20\times1.24$ & 2.198 (2.196--2.201) & 1.242 (1.233--1.245) & 1.00 / 1.00\\
 & $1.69\times1.69$ & 1.692 (1.689--1.696) & 1.686 (1.682--1.688) & 0.95 / 0.80\\
 & $1.00\times0.05$ & 1.001 (0.999--1.002) & 0.092 (0.010--0.133) & 1.00 / 0.10\\
2001-05-09 (0.65\,Jy, 66\,M$\lambda$, $\theta_{\rm lim}=0.104$) & $2.20\times1.24$ & 2.203 (2.192--2.213) & 1.242 (1.214--1.248) & 1.00 / 1.00\\
 & $1.69\times1.69$ & 1.704 (1.691--1.715) & 1.678 (1.668--1.690) & 0.95 / 0.75\\
 & $1.00\times0.05$ & 0.999 (0.984--1.007) & 0.010 (0.010--0.128) & 1.00 / 0.00\\
\hline
\end{tabular}
\tablefoot{Median and 16--84\% range of the fitted axes over 20 noise realisations, and fraction of realisations with the axis resolved. The template column gives the core flux, the longest baseline and the median resolution limit $\theta_{\rm lim}$ (mas). Each model has one jet component of 25\% of the core flux, 4\,mas from the core at PA $76^\circ$.}
\end{table*}

To test the procedure, we replaced the visibilities of two J1925+2106 S-band epochs by known models with the real $uv$ coverage and noise, and fitted them as above (Table~\ref{tab:recovery}). The Bayesian information criterion chose the correct number of components in all 120 fits, and the axes are recovered without bias: for the cores larger than the resolution limit, the median offset is within $0.34$ times the error and at most 1\% of the size. A core like that of J1925+2106 is recovered at $1.24$\,mas, and an isotropic core of 1.69\,mas, the \NEtwo{} prediction for J1925+2106 at 2.3\,GHz, at 1.68--1.70\,mas, so the fits would not hide the predicted broadening. For a round core the axial ratio reaches its bound and the formal errors grow, so in 5--25\% of the realisations an axis fails the $3\sigma$ test although its value is correct. A minor axis of 0.05\,mas is correctly left unresolved: its UL is the resolution limit, 0.078 and 0.105\,mas, under convention (ii) of Appendix~\ref{app:ownfits}, but 0.3--3.9\,mas under convention (i). %

We also refitted the 21 S-band epochs of J1925+2106 with the global optimiser of Appendix~\ref{app:ownfits}. It lowers $\chi^2$ by more than $\chi^2_\nu$ in 13 of them, with nearly identical model amplitudes. In 16 epochs the elliptical core remains the brightest component, and where its minor axis is resolved in both fits the two agree (median ratio 0.98, eight epochs). In the other five the elliptical component describes the inner jet and the core is circular: in four its diameter is 0.97--1.85\,mas (0.57--1.09 times the \NEtwo{} prediction), against earlier minor axes of 0.91--1.29\,mas, and in one it is unresolved. The decomposition of the inner few milliarcseconds is therefore not unique at the 1-mas level, a further reason why a single sightline cannot test the model (Appendix~\ref{sec:j1925}). %

\section{Beam-aware fits of a random plane subsample}\label{app:ownfits}

\begin{figure*}
\centering
\includegraphics[width=\textwidth]{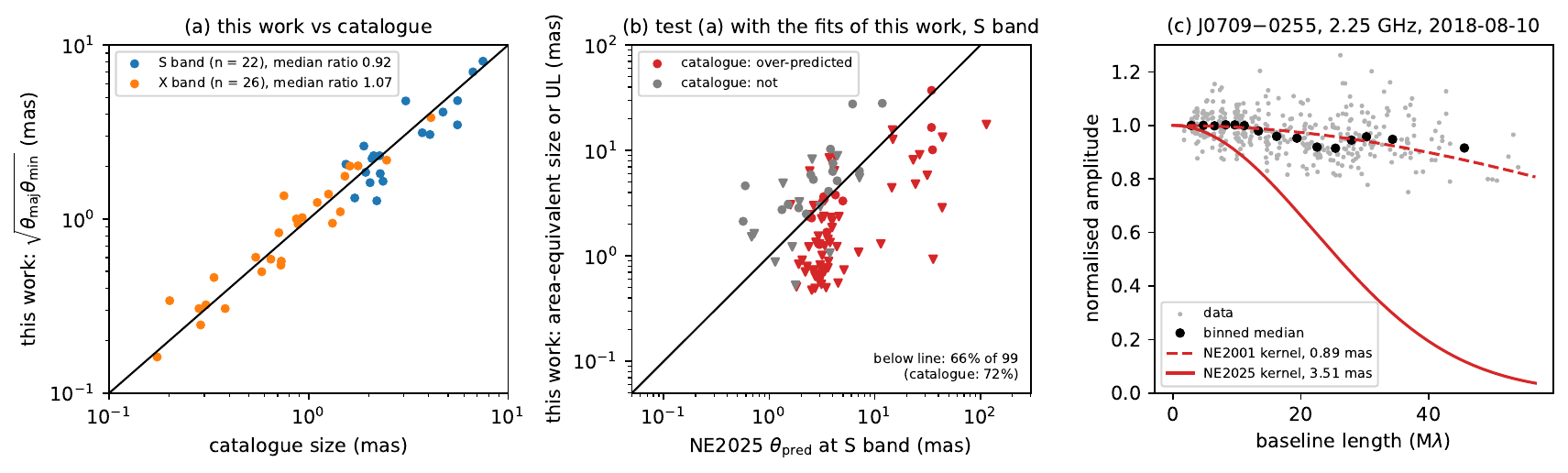}
\caption{Beam-aware fits of this work for 100 random sources at $|b|<5^\circ$. (a) Area-equivalent size $\sqrt{\theta_{\rm maj}\theta_{\rm min}}$ against the catalogue size (Sect.~\ref{sec:sizes}), for sources resolved in both. (b) Test (a) at S-band with the area-equivalent size of this work, or its UL with convention (ii) (triangles), against the \NEtwo{} prediction; red: decisively over-predicted with the catalogue sizes. (c) Visibility amplitudes of J0709$-$0255 (grey; black: binned medians), normalised to the shortest baselines, and the amplitude that the \NEone{} (dashed) and \NEtwo{} (solid) scattering kernels alone would impose.}
\label{fig:ownfits}
\end{figure*}

We drew 100 of the sources at $|b|<5^\circ$ at random and took from Astrogeo the five most recent epochs per band: 430 S-band and 461 X-band files, of which one X-band file has no valid weights. Each file was fitted with an elliptical Gaussian core plus one to three circular components; the number of components was chosen by the Bayesian information criterion, and the spread between models was added to the errors. After removing fits with $\chi^2_\nu>20$, 425 S-band and 452 X-band epochs remain, 99 sources in each band with a median of five epochs. Epochs are combined as in Sect.~\ref{sec:sizes}. %

The subsample is limited by the data volume and the fitting cost, but it suffices for our purpose. For 99 sources drawn without replacement from 311, the 95\% interval of the population fraction under the calibrated test (hypothesis B, defined below) is 0.57--0.72 (exact hypergeometric 0.56--0.72). The subsample is representative: the catalogue test gives 0.72 on it and 0.71 on the other 212 sources (Fisher $p=0.89$), and the distributions of $l$, $|b|$, catalogue size and $\Ra$ do not differ (KS $p\ge0.35$). The comparison with the catalogue is paired on the same sources: the two tests agree for 78 of the 99, and the two discordant groups, of 7 and 14 sources, do not differ significantly (McNemar $p=0.19$). %

A resolved axis enters the test as its size plus $2\sigma_\theta$. For an unresolved axis we compare four conventions: (i) as for J1925+2106, the larger of the resolution limit and the size plus $2\sigma_\theta$; (ii) the larger of the resolution limit of \citet{lobanov2005} and the size; (iii) as (ii) with twice the limit; and (iv) as (ii) with the limit scaled by the ratio of the 95th-percentile baseline length to that projected on the axis, which accounts for anisotropic $uv$ coverage (median factor 1.22 for the minor axis at S-band). Convention (i) fails for compact elongated cores. When the minor axis collapses to the axial-ratio bound, its formal error diverges: for J0709$-$0255 it is $0.009\pm13.4$\,mas, and the UL is 26.8\,mas, although the amplitudes stay flat out to the longest baselines, where the \NEtwo{} kernel alone would have made them fall steeply (Fig.~\ref{fig:ownfits}c). For \NEtwo{}, conventions (ii)--(iv) give 0.64--0.66 at S-band against 0.72 with the catalogue, and 0.18--0.23 at X-band against 0.21 (Table~\ref{tab:ownfits}); for (ii) the verdicts agree for 79 of the 99 sources in each band. %
\paragraph{Calibrated test.} The calibrated test of Sect.~\ref{sec:robust} replaces these conventions with a direct test on the visibilities. We parametrise the core by its area-equivalent diameter $d$ and axial ratio, so that a bound on $d$ is a box constraint and a collapsed axis cannot hide a large core, and compare two hypotheses with the unconstrained fit: (A) $d\ge\theta_{\rm pred}$, and (B) $d\ge\theta_{\rm pred}$ with every jet component at least $\theta_{\rm pred}$ as well. (B) is the physical hypothesis, because scattering convolves the whole image with the kernel. (A) lets a compact jet component carry the compact emission under the null hypothesis and therefore excludes less. We use $\Delta\chi^2=(\chi^2_{\rm H}-\chi^2_{\rm free})/\chi^2_{\nu,{\rm free}}$, with $\chi^2_{\rm free}$ the lowest $\chi^2$ found under any hypothesis, since each is a subset of the free model. An epoch excludes a hypothesis if the free core is smaller than $\theta_{\rm pred}$ and $\Delta\chi^2\ge2.71$, and a source excludes it if more than half of its epochs do. %

\paragraph{Optimiser.} Each hypothesis is minimised by a memetic genetic algorithm. The initial population holds the earlier best fit, the solutions of the other hypotheses moved into the new bounds, and 16 random models (jet components anywhere within ten beams or 1.5 times the largest earlier jet offset, log-uniform sizes, random flux shares), each refined by bounded least squares with the analytic Jacobian. Three generations of ten children follow, made by crossover (the core and each flux-ordered jet component taken from either parent) and mutation, and the best solutions are refined fully. We then compute $\chi^2$ at fixed $d$ on 26 logarithmically spaced diameters up to $5\theta_{\rm pred}$, plus $\theta_{\rm pred}$ and $\theta_{\rm pred}/1.2$, each fit started from its neighbour, sweeping up and down from every solution and refining three times from both neighbours. This continuation found broad, halo-like cores near $\theta_{\rm pred}$ that the genetic algorithm alone had missed. Clustering the final population (single linkage on $\log d$, axial ratio and positions in beams) shows two or more distinct minima within $\Delta\chi^2<10$ in 59\% of the epochs. Compared with the earlier least-squares fits from three starts (Appendix~\ref{app:fits}), $\chi^2$ is lower by more than $\chi^2_\nu$ in 57\% of the epochs (by more than $10\chi^2_\nu$ in 35\%), and $d$ differs by more than 20\% in 43\%. The lower $\chi^2$ often comes with a relabelling: the elliptical component becomes a faint, broad one, and a compact circular component next to it carries the core emission. The conventions read the size of the core component, so they use the fits of Appendix~\ref{app:fits}, which start from a dominant compact core at the phase centre. Refitted with the global optimiser and the same model selection, (ii)--(iv) give 0.55--0.56 and (i) 0.23, and the area-equivalent size is 1.18 times the catalogue size (25 sources), because the elliptical component is then not always the core. The calibrated test constrains every component and is not affected; its requirement $d_{\rm free}<\theta_{\rm pred}$ only makes it conservative, since 85 epochs have $\Delta\chi^2_{\rm B}\ge2.71$ but a larger free elliptical component. %
 Profiles of $\chi^2$ against $d$ from the earlier fits jumped by factors of 10--100 between neighbouring diameters, whereas those of the new optimiser are smooth. %
A second run with independent random seeds, on one epoch of each of 85 sources, finds a free fit lower by more than $\chi^2_\nu$ for 15\% of them, but the verdicts of (B) and (A) at $\Delta\chi^2=2.71$ change for only 2\% and 1\% of the epochs. %

\paragraph{Calibration.} For (B) we convolved each data set with the predicted kernel, restored the thermal noise and refitted. This makes every component at least $\theta_{\rm pred}$, the null hypothesis of (B). At $\Delta\chi^2=2.71$, 9.6\% of the 425 epochs and 3\% of the sources are excluded falsely; a false-exclusion rate of 5\% per epoch requires $\Delta\chi^2=7.84$. The injection places each component above the boundary, at $(\theta^2+\theta_{\rm pred}^2)^{1/2}$, but for the 272 epochs whose free core is smaller than $\theta_{\rm pred}$ the injected core is a median 1.04 times $\theta_{\rm pred}$ (16--84\%: 1.00--1.20), so the calibration is close to the hardest case. For (A) the hardest case is a core exactly at the bound, so we convolved each of the 272 data sets whose fitted core is smaller than $\theta_{\rm pred}$ with the circular kernel that brings it to $d=\theta_{\rm pred}$. Then 14\% of the epochs and 4\% of the sources are excluded falsely at 2.71, and 5\% of the epochs at 8.13. We therefore use 2.71 at the source level and report the per-epoch thresholds as a stricter variant. %

\paragraph{Results.} With (B), \NEtwo{} decisively over-predicts a fraction 0.65 of the 99 sources at S-band (0.64 at the threshold 7.84; 0.62 and 0.59 with a 20\% allowance; Table~\ref{tab:ownfits}). With (A) the fraction is 0.47 (0.38 with a 20\% allowance; 0.35 and 0.24 at 8.13). All 47 sources decisive under (A) are decisive under (B). Of the 43 sources whose verdict depends on the UL convention, 35 are decisive under (B), and (B) agrees with conventions (ii)--(iv) for 81--83\% of the sources and with (i) for 62\%. %

\paragraph{Visibility bound.} We tested the bound of Sect.~\ref{sec:robust} by injection. Gaussian kernels of 1--6\,mas injected into real data give bounds 1.1--1.9 times their size, never below it. The assumption of a non-increasing intrinsic amplitude fails for a double source, whose visibility oscillates with baseline. We therefore injected a core and a compact secondary component (flux ratio 0.1--1, separation 0.5--8\,mas), scattered by isotropic kernels of 1--4\,mas, into the coverage of 20 real S-band data sets: in none of 4800 cases did the isotropic or the area bound fall below the kernel, and the isotropic bound was at least 1.08 times its size. The bound assumes a Gaussian kernel, but for Kolmogorov kernels injected into 20 real data sets the isotropic bound is a median 1.31--2.25 times the image FWHM and never less than 1.09 times. %

\begin{table}[h!]
\caption{Fraction of the subsample decisively over-predicted at $|b|<5^\circ$ (\NEone{} / \NEtwo{}).} %
\label{tab:ownfits}
\small\setlength{\tabcolsep}{3pt}
\begin{tabular}{lcc}
\hline\hline
 & S-band & X-band\\
\hline
Catalogue sizes & 0.32 / 0.72 & 0.06 / 0.21\\
This work, (ii) resolution limit & 0.32 / 0.66 & 0.06 / 0.23\\
This work, (iii) twice the limit & 0.18 / 0.64 & 0.04 / 0.18\\
This work, (iv) direction-aware limit & 0.26 / 0.65 & 0.05 / 0.22\\
This work, (i) size $+\,2\sigma_\theta$ & 0.04 / 0.30 & 0.00 / 0.05\\
This work, (i), major axis only & 0.04 / 0.37 & 0.00 / 0.05\\
Calibrated test, all components & -- / 0.65 & --\\
\quad with a 20\% allowance & -- / 0.62 & --\\
Calibrated test, core only & -- / 0.47 & --\\
\quad with a 20\% allowance & -- / 0.38 & --\\
Visibility bound, isotropic & 0.08 / 0.56 & 0.01 / 0.07\\
Visibility bound, axial ratio $\le2$ & 0.03 / 0.22 & 0.00 / 0.05\\
Visibility bound, any anisotropy & 0.01 / 0.09 & 0.00 / 0.04\\
\hline
This work / catalogue size, median & 0.92 (22) & 1.07 (26)\\
\hline
\end{tabular}
\tablefoot{With the catalogue sizes, with the fits of this work under each UL convention and with the calibrated test on them, and with the visibility bound; 99 sources (100 for the S-band visibility bound, whose catalogue fractions are 0.32 / 0.71).}
\end{table}
\end{appendix}

\end{document}